\documentclass[aps,prx,reprint,amsmath,amssymb]{revtex4-2}

\usepackage{graphicx}
\usepackage{bm}
\usepackage{isomath}

\newcommand{\E}{\mathbb{E}}
\newcommand{\R}{\mathbb{R}}
\DeclareMathOperator{\tr}{tr}
\DeclareMathOperator{\diag}{diag}
\newcommand{\dd}{\mathrm{d}}
\newcommand{\trans}{^{\mathrm{T}}}
\newcommand{\vct}{\vectorsym}
\newcommand{\mat}{\mathbf}
\DeclareMathOperator{\col}{col}
\newcommand{\Id}{\mat{I}}
\newcommand{\order}{\mathrm{O}}
\newcommand{\appref}[1]{Appendix~\ref{#1}}

\begin{document}

\title{Collective Modes of Expert Differentiation in Mixture-of-Experts Models}

\author{Xinyu Zhang}
\email{xinyu.zhang@zju.edu.cn}
\affiliation{Zhejiang Institute of Modern Physics, School of Physics, Zhejiang University, 866 Yuhangtang Rd, Hangzhou, Zhejiang, 310058, China}

\date{\today}

\begin{abstract}
An important problem in the theory of deep learning is to relate the microscopic origin of a collective instability to its growth rate and observable signatures. In mixtures of experts, the router distributes the training signal among the experts, whose outputs in turn influence the router gradient. We show that this feedback can amplify differences between initially identical experts even when the experts and the router are separately stable. For gradient descent with a fixed learning rate and preconditioner in each sector, the expert and router response times along a single critical mode add to set the time scale of growth and relaxation as its restoring force vanishes. Permutation symmetry can hide this growth from the combined output to first order. With the mean expert and router parameters fixed, we construct two tasks with identical parameter trajectories and full-batch mean losses along a split into two equal groups but different numbers of unstable groups. We trace this difference to a cubic interaction that vanishes along the split and derive its coefficient from the training signal at duplication. If this coefficient is fixed and nonzero, its sign selects the unstable group near onset for a given direction of separation. Measurements in a replicated language-model layer support the additive law and confirm the predicted selection. In a pretrained sparse layer, a scalar approximation to the coupling accurately predicts measured short-term distances between trajectories yet admits learning rates that a directional curvature test rules out for the linearized update at the checkpoint.
\end{abstract}

\maketitle

\section{Introduction}

Across many areas of physics, coupling two individually stable subsystems can give rise to a collective instability. When this instability breaks a symmetry, an observable invariant under that symmetry can be blind, to first order, to the very mode that distinguishes the emerging states. In this work, we study an analogous phenomenon in a mixture of experts (MoE)~\cite{jacobs1991adaptive,shazeer2017moe}, in which a trainable router assigns input-dependent weights to the outputs of the expert networks. We ask which interactions drive initially identical experts apart, what sets the rate at which their differences grow, and which observable responses reveal the instability.

In the original formulation of sparse upcycling, each expert in an MoE layer is initialized with the weights of the pretrained feed-forward network (FFN) that the layer replaces~\cite{komatsuzaki2023upcycling}. Redistributing the routing weights among identical copies preserves the output whenever their total weight on each input is unchanged. If the router favors different copies on different inputs, their task gradients can differ even when their mean routing weights agree. To distinguish this relative drift from instability, we consider \emph{uniform duplication}, in which identical copies receive equal routing weights on every input and hence identical task gradients. A router perturbation can still redistribute the training signal among the copies, and the resulting differences in their outputs can reinforce that perturbation through the router gradient.

Equal task gradients alone leave the stability of the copies undetermined. A related distinction arises in network widening, where replicating a hidden unit can preserve the network function yet turn a loss minimum into a saddle point~\cite{fukumizu2000local,fukumizu2019semiflat}. In an MoE, a joint perturbation can lower the loss once the feedback overcomes the restoring forces of the two sectors. In units set by these forces, the strongest coupling below threshold fixes both the minimum worst-case relative error of separate gradient predictions and the fastest asymptotic relaxation attainable with separate fixed preconditioners. Above threshold, a change of batch can rotate the growing mode so far that the original perturbation contracts. In a replicated SmolLM2 layer, the leading expert directions on different batches are nearly orthogonal, and averaging the losses restores stability in the subspace we perturb.

When a mode loses its restoring force at a simple crossing, its growth or decay rate vanishes linearly with distance from threshold. With a fixed learning rate and preconditioner in each sector, the experts and router evolve simultaneously, yet their response times along the mode add to set the time scale of this critical slowing down. How the rate appears in the outputs depends on symmetry. Exchanging two copies together with their routing weights reverses their output difference and preserves the combined output. A mode that changes sign under this exchange can therefore appear linearly in the difference but only at second or higher order in the combined output. For a single mode in the linear regime, a nonzero leading quadratic response has twice the logarithmic rate of the linear response.

In fully connected committee machines, specialization breaks the permutation symmetry among hidden units~\cite{schwarze1992committee,saad1995online}. In teacher--student mixtures of experts, symmetry breaking allows the router to assign different regions of the input space to different experts~\cite{kang1996statmechmoe,huh2000online}. We call a state with two distinct groups of equal size a \emph{balanced split} if the expert parameters and the corresponding router parameters are identical within each group. Permutations within each group then remain a symmetry. Does the history of the separation between groups determine whether either group can split further?

With the mean expert and router parameters fixed, we construct two tasks with identical parameter trajectories and full-batch mean losses along a balanced split. At the same stationary split near onset, both groups are unstable in one task and only one in the other. A cubic interaction vanishes along the split but acts on differences within each group. For a split emerging from a single critical channel, we derive the cubic coefficient from the training signal along that channel at uniform duplication. If the coefficient is fixed and nonzero, its sign selects the unstable group near onset for a given direction of separation. Differences within that group then grow faster than the separation between groups relaxes. Perturbations within each group in the replicated SmolLM2 layer confirm the predicted selection and reveal the interaction strength.

The distinction between motion and stability extends to trained layers. When the loss has positive curvature in every direction, the stiffest mode sets the local upper limit on the learning rates, however weakly it is excited. In a pretrained OLMoE layer with fixed expert assignments, a scalar approximation to the coupling accurately predicts short-term distances between trajectories but admits learning rates that a directional curvature measurement rules out for the linearized update.

The rest of the paper is organized as follows. Section~\ref{sec:model} introduces the model and a two-expert prototype, and Sec.~\ref{sec:formation} derives the microscopic expert--router interaction. Section~\ref{sec:dynamics} connects separate gradient prediction to collective relaxation and gives a test of sector independence. Section~\ref{sec:critical-dynamics} develops the theory of critical slowing down and examines how a change of batch can redirect an instability. Section~\ref{sec:split} studies the stability of a split into two groups. Section~\ref{sec:training} applies these results to training and tests the stability of a pretrained sparse layer. Section~\ref{sec:discussion} discusses the broader physical questions. Appendices~\ref{app:fixed-output}--\ref{app:limits} treat mixed curvature, routing constraints, and the bounds on prediction and relaxation. Appendices~\ref{app:relaxation} and~\ref{app:within} derive the nonlinear and transverse responses, and Appendices~\ref{app:olmoe} and~\ref{app:smollm} describe the measurements on pretrained layers.

\textbf{Notation.} We stack column vectors with $\col$ and write $\mathrm T$ for transpose. Inner products and norms are Euclidean unless specified. Subscripts $\mathrm F$ and $\mathrm{op}$ denote Frobenius and operator norms. For scalar $q$ and vector $\vct f$ depending on column vectors $\vct x,\vct u$, we use
\begin{equation}
\begin{gathered}
 {}[\nabla_{\vct x}q]_i=\frac{\partial q}{\partial x_i},
 \qquad [\mat J_{\vct f,\vct x}]_{ij}=\frac{\partial [\vct f]_i}{\partial x_j},\\
 {}[\nabla^2_{\vct x\vct u}q]_{ij}
 =\frac{\partial}{\partial u_j}\left(\frac{\partial q}{\partial x_i}\right).
\end{gathered}
\end{equation}
Thus Jacobian rows index outputs. In a mixed Hessian the first index specifies the gradient and the second the perturbation.

\section{Model, learning dynamics, and observables}\label{sec:model}

Even at equal mean routing weights, initially identical experts can separate because their gradients differ at duplication or because a perturbation grows from a state in which the gradients agree. To distinguish these mechanisms, we follow the individual expert outputs and their weighted sum as the experts and the router evolve together.

\subsection{Block output and expert differences}\label{sec:block-output}

Consider an MoE block with a router and $N$ expert networks $\vct f_i$, $i=1,\ldots,N$. We fix all parameters outside the block and the input representations $\vct h_t\in\R^{d_h}$ at token positions $t=1,\ldots,M$.

We hold the routing support (the set of selected experts) fixed for each token and assume that the routing weights and expert outputs vary smoothly with the parameters. The joint coordinates $\vct z=\col(\vct x,\vct u)$ specify the vectorized expert parameters $\vct W_i(\vct x)$ and router parameters $\vct\Theta(\vct u)$. We denote the two sectors by $X$ and $U$, respectively, and use the same subscripts for derivatives with respect to $\vct x$ and $\vct u$.

For a single input $\vct h$, the block output is
\begin{equation}
\begin{aligned}
\bm{\mathcal F}(\vct h;\vct z)
={}&\sum_{i=1}^{N}\mathcal G_i(\vct h;\vct\Theta(\vct u))\vct f_i(\vct h;\vct W_i(\vct x))\\
&+\bm{\mathcal F}_{\mathrm{res}}(\vct h),
\end{aligned}
\label{eq:routed}
\end{equation}
where $\mathcal G_i$ is the routing weight assigned to expert $i$ and $\bm{\mathcal F}_{\mathrm{res}}(\vct h)$ is a residual contribution independent of $\vct z$. Suppressing parameter arguments where clear, we stack the outputs in token order to form
\begin{equation}
\widetilde{\bm{\mathcal F}}(\vct z)
=\col_{t=1}^{M}\bm{\mathcal F}(\vct h_t;\vct z)
\in\mathcal Y=(\R^{d_h})^M.
\end{equation}

Let $g_i$ denote the router logit for expert $i$ on this input. Dense softmax routing assigns the corresponding softmax probability $\mathcal G_i=p_i$, whereas sparse routing assigns zero weight to unselected experts.

We use $\E_t$ for the uniform average over tokens and compare all experts, including those skipped by sparse routing, on the same inputs. At each token we subtract the unweighted mean $\overline{\vct f}(\vct h_t)$ over experts from each expert output. Stacking these differences by expert and then by token and dividing by the square root of the number of expert--token pairs gives the \emph{expert-output contrast} $\vct d\in\R^{NMd_h}$. Its squared norm is the expert-output variance averaged over tokens,
\begin{equation}
\mathcal V=\|\vct d\|^2
=\frac{1}{N}\sum_{i=1}^{N}\E_t[\|\vct f_i(\vct h_t)-\overline{\vct f}(\vct h_t)\|^2].
\end{equation}
The variance $\mathcal V$ is the equally weighted ensemble ambiguity of Krogh and Vedelsby~\cite{krogh1994ensembles}, summed over output components. On these inputs, $\mathcal V$ measures functional separation. Semantic specialization concerns how the relative performance of the experts varies across tasks or domains.

\subsection{Loss and learning dynamics}

The downstream loss $\ell:\mathcal Y\to\R$ may couple distinct token positions. With $L_{\mathrm{task}}=\ell\circ\widetilde{\bm{\mathcal F}}$, the total loss is
\begin{equation}
L=L_{\mathrm{task}}+L_{\mathrm{aux}},
\end{equation}
where $L_{\mathrm{aux}}$ includes regularization and load-balancing penalties when present.

We write $\mat H$, $\mat H^{\mathrm{task}}$, and $\mat H^{\mathrm{aux}}$ for the Hessians of the total loss and its two components. We denote the sector blocks by $\mat H_{AB}=\nabla^2_{AB}L$ for $A,B\in\{X,U\}$ and abbreviate $\mat H_{AA}$ as $\mat H_A$. We use the same convention for the two contributions. For $C^2$ losses, $\mat H_{XU}=\mat H_{UX}\trans$. The same reciprocity holds separately for task and auxiliary responses.

We use simultaneous preconditioned gradient descent,
\begin{equation}
\vct z_{n+1}=\vct z_n-\mat{\Gamma}\nabla_{\vct z}L(\vct z_n),
\end{equation}
where $n$ indexes updates and the constant symmetric positive-definite matrix $\mat\Gamma$, called the mobility, combines the learning rates and preconditioners. Ordinary gradient descent corresponds to $\mat\Gamma=\eta\Id$, where $\Id$ denotes the identity on the space indicated by subscript or context. Even when separate preconditioners give a block-diagonal mobility with blocks $\mat\Gamma_X$ and $\mat\Gamma_U$, the update Jacobian
\begin{equation}
\mat J=\Id-\mat\Gamma\mat H
\end{equation}
can couple the sectors through the off-diagonal Hessian blocks. At a stationary point each eigenvalue of this Jacobian is the multiplier of a mode, the factor by which one step changes its amplitude.

\subsection{Feedback between two experts}\label{sec:prototype}

\begin{figure}
\includegraphics[width=\columnwidth]{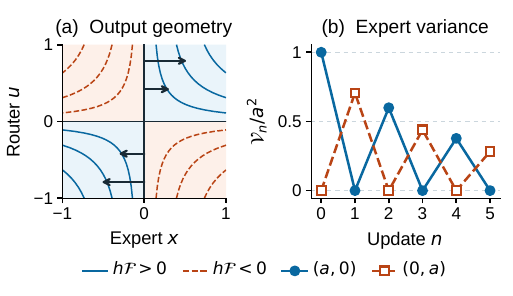}
\caption{Expert separation hidden from the mixture output. (a) Contours of the signed margin $h\mathcal F(h)$. Arrows show the expert component of the negative task gradient at $x=0$. (b) Normalized expert-output variance $\mathcal V_n/a^2$ from $(a,0)$ and $(0,a)$ with $a=0.5$, $\mu=0.55$, and $\eta=1/\mu$. Both trajectories have zero mixture output and task loss $\log 2$ at every step.}
\label{fig:hidden-differentiation}
\end{figure}

Consider equiprobable inputs $h=\pm1$ with labels $y=h$, constant expert outputs $x$ and $-x$, and router logits $uh$ and $-uh$, respectively. With dense softmax routing and no residual connection, we use the mixture output as the binary classification logit and add a quadratic penalty of strength $\mu>0$, giving
\begin{equation}
\begin{aligned}
\mathcal F(h)&=hx\tanh u,\\
L(x,u)&=\log(1+\mathrm e^{-x\tanh u})+\frac{\mu}{2}(x^2+u^2).
\end{aligned}
\end{equation}
Each expert receives a mean routing weight of $1/2$, and $\mathcal F(h)$ vanishes along both coordinate axes. Along the router axis $x=0$, however, a gradient step of size $\eta$ in the half-differences $(x,u)$ gives $x'=\frac{\eta}{2}\tanh u$, so reversing the routing preference reverses the initial relative motion of the experts [Fig.~\ref{fig:hidden-differentiation}(a)].

Near the origin,
\begin{equation}
L-L(0,0)=\frac{\mu}{2}(x^2+u^2)-\frac{1}{2}xu
+\order\bigl((x^2+u^2)^2\bigr).
\label{eq:prototype-local-cost}
\end{equation}
For $0<\mu<1/2$, a small displacement along either axis raises the loss, whereas a displacement along $x=u$ lowers it because the router favors the expert that improves the prediction on each input.

Unequal routing weights thus allow the expert gradients to differ at fixed output. At the symmetric point both gradients vanish, yet a small joint perturbation along $x=u$ grows for $0<\mu<1/2$. In the stable regime $\mu>1/2$ of panel (b), choosing $\eta=1/\mu$ makes the penalty cancel the current displacement at every step. The task gradient then transfers the perturbation to the other axis, keeping the mixture output zero throughout (\appref{app:prototype-axes}).

\section{The microscopic origin of expert differentiation}\label{sec:formation}

In Fig.~\ref{fig:hidden-differentiation}(a) the router changes which expert receives the training signal on each input. We now determine which part of that signal drives relative motion and how the same quantity enters the stability problem.

\subsection{Redistribution of the training signal}

Let $\vct\omega=\nabla_{\widetilde{\bm{\mathcal F}}}\ell=\col_{t=1}^{M}\vct\omega_t$ denote the downstream loss gradient, where $\vct\omega_t\in\R^{d_h}$ is the component for token $t$ (including any token aggregation weights). For each sector $A\in\{X,U\}$, let $\vct\zeta_A=\nabla_A L_{\mathrm{task}}$. Applying the chain rule to Eq.~\eqref{eq:routed} gives
\begin{subequations}
\begin{gather}
\vct\zeta_X=\sum_{t,i}\mathcal G_i(\vct h_t)(\mat J_{\vct f_i,X}(\vct h_t))\trans\vct\omega_t,\label{eq:sector-gradients-a}\\
\vct\zeta_U=\sum_{t,i}\nabla_U\mathcal G_i(\vct h_t)\langle\vct\omega_t,\vct f_i(\vct h_t)\rangle .
\end{gather}
\end{subequations}

At fixed downstream gradient, routing weights scale the token contributions to the expert gradient, while the inner products of the expert outputs with the downstream gradient weight the routing derivatives. Differentiating the expert gradient with respect to the router gives two terms. The derivative of the routing weights describes redistribution (network curvature), and that of the downstream gradient describes the response through the linearized output (the pullback). For convex $\ell$, the second contribution is the mixed block of the generalized Gauss--Newton matrix~\cite{schraudolph2002curvature,martens2020naturalgradient}. It vanishes for router perturbations that preserve the output to first order (\appref{app:gradient-response}).

To isolate redistribution, we divide the routing weight of an expert between identical copies. In network widening, distributing the outgoing weights of a replicated unit among its copies preserves the network function~\cite{chen2016net2net}, while splitting a component in fixed proportions can preserve stationarity of the likelihood in a finite mixture model~\cite{fukumizuAkahoAmari2002}. In an MoE the proportions may depend on the input, giving the router control over which tokens contribute most to each copy's gradient. Holding all other contributions fixed, we replace a parent expert with routing weight $\mathcal G_0$ by identical copies $1$ and $2$ with share difference $\varsigma(\vct h;\vct u)\in[-1,1]$,
\begin{equation}
\begin{pmatrix}\mathcal G_1\\ \mathcal G_2\end{pmatrix}=\frac{\mathcal G_0}{2}\begin{pmatrix}1+\varsigma\\1-\varsigma\end{pmatrix}.
\label{eq:partial-copy-split}
\end{equation}
Because the two weights sum to $\mathcal G_0$ pointwise, the block output and downstream gradient remain invariant whenever the router logits and the number of experts selected per token permit this allocation (\appref{app:partial-copy-realizability}).

At each token $t$, the two copies share the same parameterization and reference weights, so their output Jacobians coincide and define a common signal per unit routing weight,
\begin{equation}
\vct a_t=M[\mat J_{\vct f_i,\vct W_i}(\vct h_t;\vct W_i)]\trans\vct\omega_t,\qquad i=1,2.
\end{equation}
For nonnegative parent weights with mean $\overline{\mathcal G}_0=\E_t[\mathcal G_0(\vct h_t)]>0$, a star denotes an average or covariance in which each token is weighted by its share of the total parent weight (\appref{app:redistribution}).

A copy index on the task gradient denotes differentiation with respect to that copy's parameters. The gradient difference separates into a mean term and a covariance term,
\begin{equation}
\begin{aligned}
\vct\zeta_1-\vct\zeta_2
&=\overline{\mathcal G}_0\E_*[\varsigma\vct a_t]\\
&=\overline{\mathcal G}_0\bigl(\E_*[\varsigma]\E_*[\vct a_t]+\operatorname{Cov}_*(\varsigma,\vct a_t)\bigr).
\end{aligned}
\label{eq:partial-copy-response-exact}
\end{equation}
For equal mean weights, $\E_*[\varsigma]=0$, so the gradient difference comes entirely from the covariance between the share difference and the training signal. This covariance changes sign with $u$ in Fig.~\ref{fig:hidden-differentiation}(a).

Equal shares on every token make the relative gradient vanish. If we fix the common expert coordinates and preserve the parent weight on each token, the equal split is stationary for the task loss in the remaining relative and routing coordinates. Differentiating Eq.~\eqref{eq:partial-copy-response-exact} along a share variation $\delta\varsigma$ with $\E_*[\delta\varsigma]=0$ yields the mixed response $\overline{\mathcal G}_0\E_*[\delta\varsigma\,\vct a_t]$ of the gradient difference.

A finite redistribution can thus induce relative drift, whereas an infinitesimal redistribution probes stability. At the stationary split, the task curvature in the router direction vanishes because the redistribution preserves the output exactly. If a router variation couples to an expert difference, the Hessian determinant in their plane is minus the square of the mixed entry. The equal split is then a saddle of the task loss [Eq.~\eqref{eq:accessible-saddle}]. If the output is preserved only to first order, its second-order change can instead make the stationary point a strict local minimum [Eq.~\eqref{eq:copy-axis-example}].

\subsection{Interaction channels at uniform duplication}

We now replace an entire FFN by $N$ identical copies and assign them equal weights on every input. At uniform duplication, a relative perturbation specifies both how the parameters change within a copy and how these changes are distributed among the copies.

Write the common FFN output as $\mat V^0\vct\phi(\vct h)$, with intermediate activation $\vct\phi(\vct h)\in\R^{d_{\mathrm{ff}}}$ and output weight matrix (down projection) $\mat V^0\in\R^{d_h\times d_{\mathrm{ff}}}$. For $N\ge2$, let $\mat X\in\R^{d_h\times d_{\mathrm{ff}}}$ and $\vct u\in\R^{d_h}$ specify the changes in the down projections and router rows. Choose a centered unit expert-index contrast $\vct c$ with $\sum_i c_i=0$ for both sector displacements,
\begin{equation}
\mat V_i=\mat V^0+c_i\mat X,\quad g_i(\vct h)=c_i\vct u\trans\vct h.
\label{eq:formation-coordinates}
\end{equation}
Here $\vct c$ determines which copies move together without changing the mean parameters, while $\vct x=\operatorname{vec}(\mat X)$ in column-major order and $\vct u$ specify the internal displacements. With all other parameters fixed, applying the same unit contrast $\vct c$ to both sectors isolates one of $N-1$ contrast subspaces whose equivalence at quadratic order follows from permutation symmetry. For the half-differences in Sec.~\ref{sec:prototype}, the unit contrast $(1,-1)\trans/\sqrt2$ gives coordinates $(\sqrt2 x,\sqrt2 u)$.

With dense softmax routing, varying only the router rows leaves the output unchanged because the experts are identical, while varying only the down projections leaves it unchanged because their displacements sum to zero. The softmax expansion about equal weights thus gives a bilinear leading term (\appref{app:contrast-pairing}),
\begin{equation}
\Delta\bm{\mathcal F} =\frac{1}{N}\mat X\vct\phi(\vct h)(\vct u\trans\vct h) +\order(\|\mat X\|_{\mathrm F}\,|\vct u\trans\vct h|^2).
\end{equation}

Contracting the mixed derivative with $\vct\omega_t$ and summing over tokens gives the mixed task block in terms of the Kronecker product $\otimes$,
\begin{equation}
\mat H_{UX}^{\mathrm{task}}(0)
=\frac{1}{N}
\sum_t\vct h_t
(\vct\phi(\vct h_t)\otimes\vct\omega_t)\trans .
\label{eq:mixed-hessian-explicit}
\end{equation}
Each token contributes an outer product of rank at most one, coupling the router feature $\vct h_t$ to the down-projection gradient contribution $\vct\phi(\vct h_t)\otimes\vct\omega_t$. Even at task stationarity of the common down projection, where $\sum_t\vct\phi(\vct h_t)\otimes\vct\omega_t=0$, the outer products with $\vct h_t$ need not cancel. The mixed block then equals the token covariance between the router feature and the unit-weight training signal $\vct a_t=M(\vct\phi(\vct h_t)\otimes\vct\omega_t)$, divided by $N$. The reweighting covariance that drives the copies apart in Eq.~\eqref{eq:partial-copy-response-exact} thus enters their linear stability at uniform routing.

Ordering the singular values of the mixed task block for a unit contrast as $h_1\ge h_2\ge\cdots$, we associate each singular pair with an interaction channel of strength $h_j$. At fixed inputs, common expert, and downstream loss, these strengths scale as $1/N$ by Eq.~\eqref{eq:mixed-hessian-explicit}.

By permutation symmetry, the mixed block acts identically on all centered unit contrasts, a consequence of Schur's lemma~\cite{serre1977representations} (\appref{app:contrast-pairing}). Orthogonal contrasts decouple at quadratic order, so the same internal channel occurs for every independent way of separating the copies. An equivariant update commutes with these permutations and preserves an exactly symmetric state. An instability determines whether a small departure from that state grows.

In sparse routing, restrictions on which experts can be selected together can lift this degeneracy. The distinction between applying softmax before and after selection~\cite{he2024upcycling} matters even when a single expert is selected. Renormalizing its weight fixes the weight at unity and removes this source of feedback. Switch routing retains the original softmax probability~\cite{fedus2022switch}, so the router can still redistribute the training signal (\appref{sec:sparse-channels}).

\section{When expert--router feedback destabilizes a collective mode}\label{sec:dynamics}

The mixed block tells us which expert displacement a router perturbation favors. Whether that displacement grows depends on the restoring forces in the two sectors. Reversing just the router displacement gives a \emph{reflected pair} of joint displacements with opposite mixed terms and identical sector costs.

\subsection{Curvature of a reflected pair}\label{sec:block-stability}

We call a quadratic loss restoring on a subspace if its Hessian is positive definite there. We use $\succeq$ for the positive semidefinite ordering. Assume positive curvature of the total loss within each sector,
\begin{equation}
\mat H=\begin{pmatrix}\mat H_X&\mat H_{UX}\trans\\\mat H_{UX}&\mat H_U\end{pmatrix},
\qquad \mat H_X,\mat H_U\succ0.
\end{equation}

With separate penalties, $\mat H_{UX}$ is simply the transpose of the mixed task block $\mat H_{XU}^{\mathrm{task}}$ of Sec.~\ref{sec:formation}. At uniform duplication, only reweighting contributes for centered changes in the down projections and router rows, whereas both redistribution and changes in the downstream gradient can contribute in a trained sparse layer. In either case, negative curvature appears when the interaction more than offsets the combined restoring cost along some direction.

To compare the coupling with the restoring forces, we measure displacements $\vct x$ and $\vct u$ from the reference in units set by the respective sector curvatures. For any positive-definite metric $\mat G$, write $\|\vct v\|_{\mat G}^2=\vct v\trans\mat G\vct v$. In the resulting restoring coordinates $\col(\mat H_X^{1/2}\vct x,\mat H_U^{1/2}\vct u)$, the normalized mixed block and its largest singular value are
\begin{equation}
\mat K=\mat H_U^{-1/2}\mat H_{UX}\mat H_X^{-1/2},
\end{equation}
\begin{equation}
\begin{aligned}
\kappa&=\|\mat K\|_{\mathrm{op}}\\
&=\sup_{\vct x\ne0,\,\vct u\ne0}
\frac{|\vct u\trans\mat H_{UX}\vct x|}{(\vct x\trans\mat H_X\vct x)^{1/2}(\vct u\trans\mat H_U\vct u)^{1/2}}.
\end{aligned}
\end{equation}
We use $\diag$ for diagonal or block-diagonal assembly. In the direct-sum restoring metric
\begin{equation}
\mat H_{\mathrm{bd}}=\diag(\mat H_X,\mat H_U),
\end{equation}
the total Hessian takes the form
\begin{equation}
\mat H_{\mathrm{bd}}^{-1/2}\mat H\mat H_{\mathrm{bd}}^{-1/2}=\begin{pmatrix}\Id_X&\mat K\trans\\\mat K&\Id_U\end{pmatrix}.
\end{equation}
Let $s_j$ be the singular values of $\mat K$ in nonincreasing order, with unit left and right singular vectors $\vct\psi_j,\vct\chi_j$ chosen so that $\mat K\vct\chi_j=s_j\vct\psi_j$. The normalized spectrum consists of $1\pm s_j$ and the eigenvalue one on any unpaired directions. By Sylvester's law of inertia~\cite{horn2013matrix}, the positivity criterion and negative index $\nu_-$ (number of negative eigenvalues counted with multiplicity) are
\begin{equation}
\mat H\succeq0\quad\Longleftrightarrow\quad\kappa\le1,\quad \nu_-=\#\{j:s_j>1\}.
\label{eq:normalized-stability}
\end{equation}
Thus $\mat H\succ0$ exactly when $\kappa<1$. For $\kappa>1$ there is a direction of negative curvature, which implies a saddle at a stationary point with positive-definite sector blocks. This test involves only the loss and the chosen parameter subspace.

On either side of the threshold, the \emph{restoring margin} is the minimum joint curvature relative to the sum of the separate curvatures,
\begin{equation}
\inf_{\vct z\ne0}\frac{\vct z\trans\mat H\vct z}{\vct z\trans\mat H_{\mathrm{bd}}\vct z}=1-\kappa.
\label{eq:restoring-margin}
\end{equation}

In restoring coordinates, combining the right and left singular vectors with opposite signs gives the soft mode of a reflected pair, while equal signs give the hard mode. The decrease in restoring cost for one equals the increase for the other. At the first threshold the soft mode leaves the loss unchanged to quadratic order at stationarity. Below threshold the strongest normalized coupling also equals the cosine of the smallest principal angle between the sectors in the loss metric~\cite{bjorck1973angles} (\appref{app:optimal-update}).

\subsection{Instability channels and thresholds at duplication}\label{sec:duplicate-threshold}

In a two-expert model of Gaussian regression, Rastegar~\cite{rastegar2026boundary} analyzed the stability of a balanced router by treating a small expert contrast as a slowly varying input. At uniform duplication we allow both sectors to evolve and use the singular vectors of the normalized mixed block to identify the first unstable mode and its threshold.

At uniform duplication, both diagonal task blocks vanish for the perturbations in Eq.~\eqref{eq:formation-coordinates}. A smooth penalty on the router alone leaves the expert block zero, so any nonzero mixed task block still gives a direction of negative curvature (\appref{app:mixed-hessian-general}).

To vary the restoring forces independently of the mixed task response, we introduce centered quadratic penalties of strengths $\mu,\lambda>0$, respectively. Uniform duplication remains stationary, with Hessian
\begin{equation}
\mat H
=
\begin{pmatrix}
\mu\Id_X & (\mat H_{UX}^{\mathrm{task}})\trans\\
\mat H_{UX}^{\mathrm{task}} & \lambda\Id_U
\end{pmatrix}.
\label{eq:specific-hessian}
\end{equation}
For the unit contrast, squared penalties on the expert down projections and linear router rows restrict to $\mu\|\mat X\|_{\mathrm F}^2/2$ and $\lambda\|\vct u\|^2/2$, up to constants. These penalties enter the loss Hessian directly, whereas decoupled weight decay acts through the update rule.

The singular values of $\mat K$ are $s_j=h_j/\sqrt{\mu\lambda}$, with the singular directions unchanged by this scalar rescaling. For the unit singular pair $\vct\chi_j,\vct\psi_j$, the mixed task cost on $\col(x\vct\chi_j,u\vct\psi_j)$ is $h_jxu$. As $\lambda$ decreases at fixed $\mu$, Eq.~\eqref{eq:normalized-stability} sets the threshold of each channel and the first threshold in the centered subspace,
\begin{equation}
\lambda_{\mathrm c,j}=\frac{h_j^2}{\mu},\qquad
\lambda_{\mathrm c}=\max_j\lambda_{\mathrm c,j}
=\frac{\|\mat H_{UX}^{\mathrm{task}}\|_{\mathrm{op}}^2}{\mu}.
\end{equation}

For $N-1$ equivalent contrasts, with $j$ indexing the singular pairs within a single contrast, we obtain $\nu_-=(N-1)\#\{j:h_j^2>\mu\lambda\}$. For a simple leading internal singular value, lowering $\lambda$ through the first threshold produces $N-1$ negative directions simultaneously. The quadratic loss thus selects the internal expert and router directions but leaves the grouping of the experts undetermined. At stationarity the number of multipliers above unity equals the negative index because the step-scaled Hessian $\mat\Gamma^{1/2}\mat H\mat\Gamma^{1/2}$ is congruent to $\mat H$ and similar to $\mat\Gamma\mat H$.

\subsection{Feedback below threshold}\label{sec:separate-prediction}\label{sec:optimal-relaxation}\label{sec:four-probes}

Below threshold, $\kappa$ controls both the error in predicting the two gradient responses separately and the fastest asymptotic relaxation achievable with a fixed block-diagonal mobility. For $\mat H\succ0$, let each sector predict its linear gradient response from its own displacement by any map that vanishes at zero. We measure errors relative to the norm of the true joint response, using the dual restoring norm with metric $\mat H_{\mathrm{bd}}^{-1}$. Let $E_{\mathrm{v}}$ denote the smallest worst-case relative error in the response vector over all nonzero displacements and $E_{\mathrm{n}}$ the corresponding error when comparing only the norms of the predicted and true responses.

For joint gradient descent at a stationary point, the spectral radius $\rho(\mat J)$, the largest multiplier modulus, gives the worst-case asymptotic factor per step in the linearized dynamics. Its minimum over fixed positive-definite block-diagonal mobilities coincides with both prediction errors (\appref{app:optimal-update}),
\begin{equation}
 E_{\mathrm{n}}=E_{\mathrm{v}}=\kappa
 =\min_{\mat\Gamma_X,\mat\Gamma_U\succ0}\rho(\Id-\mat\Gamma\mat H).
\label{eq:separate-gradient-minimax}
\end{equation}
Reflection explains the common bound. For $\kappa>0$ the leading soft and hard modes have the same expert displacement but elicit different expert gradient changes. Including the negative of each mode gives two pairs with the same mean squared predicted norm for any separate predictor. The true norms, however, are proportional to $1\pm\kappa$. During relaxation, reflection preserves length in the inverse mobility metric, so the same two curvatures constrain opposite ends of the spectrum. The block inverse $\mat\Gamma=\mat H_{\mathrm{bd}}^{-1}$ attains the bound by two-block scaling~\cite{eisenstat1982optimal,elsner1984note}. For nonzero coupling, every optimal linearized update exchanges the sector axes of the leading pair, as in the two-expert prototype.

The same sign reversal gives a finite-time \emph{four-probe test} of sector independence. For any pair of sector displacements, we vary both signs independently under matched updates and measure distances from the reference trajectory in a common block-diagonal metric. If the sectors evolve independently, the two probes with matching signs and the two with opposite signs must give the same mean squared distance. Each pair samples both signs in each sector, and squared distances add. Unequal means therefore reveal coupling even for nonlinear updates. Equal means alone cannot establish independence (\appref{app:reflection-retention}).

With the mobility optimized at each coupling, the soft and hard multipliers approach plus and minus unity, respectively, at threshold [Eq.~\eqref{eq:optimal-leading-reflection}]. At fixed mobility the hard mode can remain stable.

\section{Growth and relaxation near the instability}\label{sec:critical-dynamics}

The loss fixes the threshold $\kappa=1$, but the rate depends on how readily each sector moves along the critical mode. A discrete update can also amplify perturbations at positive curvature if a step overshoots the minimum.

\subsection{Two stability boundaries of a gradient step}

The inverse mobility $\mat\Gamma^{-1}$ defines the kinetic metric. The eigenvalues $\xi$ of $\mat\Gamma\mat H$ are the dimensionless \emph{kinetic stiffnesses} of the update, with eigenmodes $\vct v\ne0$ satisfying
\begin{equation}
\mat H\vct v=\xi\,\mat{\Gamma}^{-1}\vct v.
\label{eq:kinetic-mode}
\end{equation}
The normalized mode $\widehat{\vct w}=\vct v/\|\vct v\|_{\mat\Gamma^{-1}}$ has discrete multiplier $m=1-\xi$ and logarithmic rate $\gamma=\log|m|$ for $m\ne0$. At stationarity strict linear stability requires every multiplier to lie inside the unit circle. Equivalently, $0<\xi<2$ for all modes, or
\begin{equation}
0\prec\mat H\prec2\mat\Gamma^{-1},
\label{eq:joint-step-criterion}
\end{equation}
in the strict ordering of quadratic forms. The lower boundary ($m=+1$) marks the loss of restoration, whereas the upper boundary ($m=-1$) marks the onset of alternating growth at positive curvature.

Mixed curvature can destabilize a collective alternating mode even when the two isolated-sector updates are linearly stable (\appref{app:upper-boundary}). Reducing both learning rates proportionally rescales all kinetic stiffnesses without changing their signs. Sufficiently small steps suppress overshoot, whereas growth due to negative curvature persists.

\subsection{Why the sector response times add}\label{sec:rates}

A simple crossing in one invariant subspace suffices for the rate law. At uniform duplication, for example, a permutation-equivariant linearized update preserves each contrast subspace [Eq.~\eqref{eq:permutation-pairing}], so a single internal mode can become marginal in all $N-1$ contrasts simultaneously.

Consider a twice continuously differentiable family of Hessians at stationary points with $\mat H_X,\mat H_U\succ0$ and fixed $\mat\Gamma=\diag(\mat\Gamma_X,\mat\Gamma_U)\succ0$. Let a simple singular value $s$ of $\mat K$ cross unity with nonzero derivative in the control parameter. Measure the distance from this threshold by
\begin{equation}
\epsilon_s=s^2-1.
\label{eq:spectral-offset}
\end{equation}
When the other singular values remain below unity, restoration is lost as $\epsilon_s$ crosses zero from below. For relaxation the other multipliers must also lie inside the unit circle.

We denote the logarithmic rate of the critical mode on either side of the restoring threshold by $\gamma_s(\epsilon_s)$. An asterisk on the mode or its coefficients denotes evaluation at threshold. The unit right and left singular vectors $\vct\chi_*,\vct\psi_*$ determine the statically normalized null mode $\vct w_*=\col(\vct w_X,\vct w_U)$,
\begin{equation}
\vct w_X=\mat H_X^{-1/2}\vct\chi_*,\quad \vct w_U=-\mat H_U^{-1/2}\vct\psi_*.
\label{eq:modal-response-times}
\end{equation}
Since each sector contributes one unit of restoring curvature, we define its \emph{directional response time} in steps by
\begin{equation}
\tau_A^*=\|\vct w_A\|_{\mat\Gamma_A^{-1}}^2,\qquad A=X,U.
\end{equation}
Each $\tau_A^*$ is the reciprocal of the sector stiffness along that direction, obtained by dividing the restoring curvature by the squared kinetic length. It differs from the discrete decay time. Although the sectors move simultaneously, their response times add because the squared kinetic length of the null mode is
\begin{equation}
T_*=\tau_X^*+\tau_U^*.
\end{equation}
At threshold, differentiation of the simple eigenvalue~\cite{magnus1985differentiating} gives the slope of the logarithmic rate as the negative derivative of the curvature along the critical mode divided by its squared kinetic length. The change of mode direction drops out because the Hessian annihilates the mode at threshold (\appref{app:edge-slope}). Along the continued singular pair, the quadratic form $2(1-s)$ has derivative $-1$ with respect to $\epsilon_s$ at threshold, which gives the rate
\begin{equation}
\gamma_s = \frac{\epsilon_s}{\tau_X^*+\tau_U^*}+\order(\epsilon_s^2).
\label{eq:general-logarithmic-rate}
\end{equation}
The time for an $e$-fold change thus diverges as $T_*/|\epsilon_s|$ on both sides of onset. When one response time dominates the sum, accelerating the faster sector has little effect on the critical rate.

\subsection{Growth and decay in a replicated SmolLM2 layer}\label{sec:source-rates}

\begin{figure*}
\includegraphics[width=\textwidth]{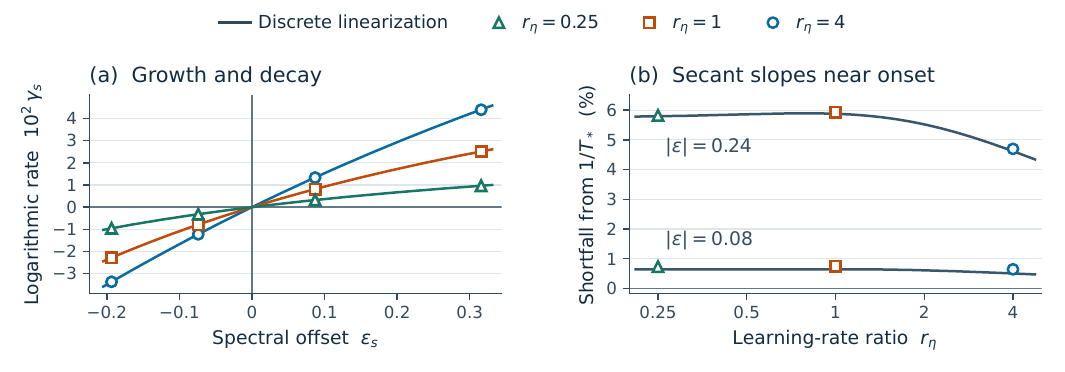}
\caption{Response times and the rate of expert differentiation in the replicated SmolLM2 layer. (a) Logarithmic growth and decay rates at three ratios of the router to the expert learning rate. Symbols give the mean of the rates fitted for opposite initial perturbations. (b) Relative shortfall of the secant slope in (a) from the predicted slope at onset. Each secant joins two points with equal and opposite fractional changes in the router penalty. The curves in both panels give the predictions of the discrete linearization at finite offsets.}
\label{fig:modal-rates}
\end{figure*}

At fixed expert learning rate, Eq.~\eqref{eq:general-logarithmic-rate} predicts diminishing gains in the slope at onset as the router responds more rapidly. Measured rates can depart from the onset law because the perturbation has finite amplitude or because the system is appreciably displaced from threshold. Linearizing the discrete update at each offset isolates the effect of distance from threshold.

We replace the FFN in one layer of pretrained SmolLM2-135M~\cite{allal2025smollm2} by four identical copies, all active on every token with initially uniform dense softmax routing. We vary only the down projections and router rows at fixed means. The balanced contrast $(1,1,-1,-1)\trans/2$ moves the pairs in opposite directions and allows their routing weights to evolve. The source batch, used to determine the mode and threshold, contains 32 distinct prefixes from SlimPajama~\cite{soboleva2023slimpajama}, each with 255 shifted targets for the mean next-token cross-entropy.

Let $\epsilon$ denote the fractional reduction of the router penalty from its critical value and $r_\eta=\eta_U/\eta_X$ the ratio of router to expert learning rates. Each sector uses a scalar learning rate with no further preconditioning. We choose equal penalty strengths at onset. The corresponding spectral offset on the source batch is $\epsilon_s=h_1^2/(\mu\lambda)-1=\epsilon/(1-\epsilon)$ [Eq.~\eqref{eq:spectral-offset}]. Both sectors contract in isolation throughout the scan.

We choose the expert learning rate to give a response time of five steps at threshold. The additive law then gives $T_*=5+5/r_\eta$. As $r_\eta$ increases from $0.25$ to $1$ and then to $4$, the longer response time shifts from the router to the experts. The second fourfold increase should therefore have a smaller effect on the slope of $\gamma_s$ versus $\epsilon_s$ at onset.

For each of the three learning-rate ratios we use four penalty offsets, $\epsilon=\pm0.08,\pm0.24$. We excite the slow mode with opposite initial displacements of Euclidean norm $a_0\simeq0.0179$ and extract the rate from the projection onto the leading singular plane [Fig.~\ref{fig:modal-rates}(a)]. For each $r_\eta$ we estimate the slope at onset from the secant of the fitted rate versus $\epsilon_s$ between opposite penalty offsets. At $\epsilon=\pm0.08$, the two successive increases in $r_\eta$ raise this slope by factors of $2.50$ and $1.60$, respectively, as predicted by the response-time sum.

The secant slopes fall short of $1/T_*$ by less than $1\%$ at $\epsilon=\pm0.08$ and by $4.7\%$--$5.9\%$ at $\epsilon=\pm0.24$. Replacing the fitted rates by the discrete linear rates changes each shortfall by less than $0.14$ percentage points [Fig.~\ref{fig:modal-rates}(b) and \appref{app:source-rate}]. Thus the larger discrepancy farther from onset arises mainly from truncating the expansion in $\epsilon_s$.

\subsection{How a change of batch redirects the instability}\label{sec:sample-mode}

A perturbation can contract on a new batch even if the strongest coupling remains above threshold. To distinguish a rotation of the growing mode from a weakening of the coupling, we transfer the source perturbation to eight new batches at fixed penalties and learning rates. At $\epsilon=+0.08$ and equal learning rates, the separation between opposite initial perturbations contracts in one step on every target. Yet the same router displacement elicits an expert response of nearly unchanged magnitude, almost orthogonal to the original expert direction. On each target, the original router direction still gives negative joint curvature when paired with a suitable expert displacement orthogonal to the source expert direction (\appref{app:transfer}).

When all batches share the same positive-definite diagonal Hessian blocks, the normalized mixed block of the mean loss is the mean of the normalized mixed blocks. Here the penalties fix both diagonal blocks at duplication. For a unit expert direction $\vct e$, the normalized mixed block $\mat K_i$ on batch $i$ gives the router gradient response $\mat K_i\vct e$ in restoring coordinates. The norm of the mean response is bounded by the root mean square (RMS) of the individual norms.

At this offset the individual couplings range from $1.035$ to $1.082$. Using the two largest singular values on each batch and the overlaps between leading expert directions, we find that the RMS is below $0.865$ for every expert direction and every subset of two or more targets [Eq.~\eqref{eq:pooled-gram} in \appref{app:average}]. Hence $\kappa<0.865$ for every such equal-weight average. For each pair of targets, at least one of the two response norms must fall below unity, ruling out a common expert direction of negative joint curvature even if the router direction is chosen separately on each batch. Throughout $0.05\le\epsilon\le0.28$, the same learning rates give linear instability on each target and stability under every such average in this contrast.

Sequential updates propagate a perturbation through a product of Jacobians, so their stability also depends on how the response to one batch projects onto the modes of the next. At 32 sequences per batch, sampling fluctuations in the high-dimensional expert space may contribute to the weak alignment. Increasing the batch size at fixed penalties would probe how much of the negative curvature persists in the population limit.

\subsection{Critical relaxation of a single contrast}\label{sec:critical-relaxation}

Near threshold, nonlinear corrections accumulate over the diverging time needed to resolve the linear rate (\appref{app:finite-time-mode-control}). For two equal groups, exchange symmetry determines the lowest allowed order of the nonlinear drift.

We vary the down projections and router rows about uniform duplication, keeping their means fixed. We use dense softmax routing, the separate quadratic costs of Sec.~\ref{sec:duplicate-threshold} and a fixed permutation-equivariant block-diagonal mobility. We divide the copies into two equal groups. The amplitude equation also applies to two experts, but we take even $N\ge4$ to allow for further splitting within each group. The update commutes with permutations within each group, so initially identical members of a group remain identical. The two groups then have opposite displacements in centered coordinates, with balanced contrast
\begin{equation}
\vct c^{\mathrm b}=\frac{1}{\sqrt N}(\underbrace{1,\ldots,1}_{N/2},\underbrace{-1,\ldots,-1}_{N/2})\trans.
\label{eq:balanced-contrast}
\end{equation}
Since exchanging the groups reverses the displacement, the loss on this invariant subspace is even under $\vct z\mapsto-\vct z$.

Consider a simple crossing at $m=+1$ on this subspace (Sec.~\ref{sec:rates}). Assume a smooth loss family with all other multipliers on the subspace strictly inside the unit circle at threshold. We normalize $\vct w_*$ by $\|\vct w_X\|_{\mat H_X}=\|\vct w_U\|_{\mat H_U}=1$ [Eq.~\eqref{eq:modal-response-times}] and define the critical amplitude
\begin{equation}
 A=\frac{1}{T_*}\vct w_*\trans\mat\Gamma^{-1}\vct z.
\label{eq:projected-critical-amplitude}
\end{equation}
On a symmetric center manifold the stable amplitudes are functions of the critical amplitude and the distance from threshold~\cite{kuznetsov2004bifurcation}. At threshold, exchange symmetry excludes quadratic terms, so the stable coordinates enter only at cubic order in $A$. The loss along the critical ray therefore determines the leading nonlinear drift (\appref{sec:quartic-cost}). Writing $A(n)$ for the amplitude at step $n$, we obtain
\begin{equation}
\begin{aligned}
&T_*[A(n+1)-A(n)]\\
 &=\epsilon_s A(n)-\beta_* A(n)^3\\
 &+\order(\epsilon_s^2|A(n)|+|\epsilon_s A(n)^3|+|A(n)|^5),
\end{aligned}
\label{eq:critical-amplitude}
\end{equation}
where the quartic coefficient is evaluated at threshold,
\begin{equation}
\beta_*=\frac{1}{6}\left.\frac{\dd^4}{\dd A^4}L(A\vct w_*)\right|_{A=0}.
\end{equation}

To leading order, Eq.~\eqref{eq:critical-amplitude} describes gradient descent in the Landau potential $-\epsilon_s A^2/2+\beta_* A^4/4$ with mobility $1/T_*$. The same sum of response times $T_*=\tau_X^*+\tau_U^*$ thus governs both linear critical slowing down and the nonlinear evolution of the split.

For $\beta_*>0$ the linear and cubic terms become comparable in magnitude at $\beta_*A^2\sim|\epsilon_s|$. At threshold the cubic drift gives $\Delta(A^{-2})\sim2\beta_*/T_*$, so a small nonzero initial amplitude on the center manifold decays algebraically,
\begin{equation}
 |A(n)|\sim\sqrt{\frac{T_*}{2\beta_*n}}.
\end{equation}
Just beyond onset, the supercritical pitchfork gives two branches $A^2=\epsilon_s/\beta_*+\order(\epsilon_s^2)$, both stable to changes in amplitude.

At fixed common coordinates, routing and the downstream loss both contribute to the fourth-order cost of the balanced contrast (\appref{sec:quartic-cost}). The routing contribution $\beta_{\mathrm r}$ is four times the coefficient of $A^4$ in the contraction of the output change with the downstream gradient at duplication. Allowing a common displacement of order $A^2$ can change the quartic coefficient even when the linear threshold remains unchanged (\appref{app:common}).

Longitudinal perturbations change the separation of the groups. A split stable to these perturbations can still be unstable to transverse perturbations that separate members of one group.

\section{Observable signatures of differentiation and the stability of a split}\label{sec:split}

At duplication, permutation symmetry constrains the lowest order at which an observable can respond to a growing mode. After a split, the symmetry that remains within each group determines which perturbations probe its stability.

\subsection{Observable rates in the linear regime}\label{sec:generic-local}

A single mode can produce different growth rates in different observables. Consider a perturbation of initial amplitude $a$ along a fixed-point mode with multiplier $m\ne0$. If the output change starts at degree $p$ on the invariant perturbation space and its degree-$p$ term is nonzero on this mode, the leading signal at fixed $n$ scales as $a^pm^{pn}$, so its norm has rate $p\gamma$. For $m<0$, the leading output change alternates in sign only when $p$ is odd.

At uniform duplication $\vct d=\vct0$, so a linear change in $\vct d$ gives a quadratic change in $\mathcal V$. By Eq.~\eqref{eq:formation-coordinates}, $\mathcal V=\frac{1}{N}\E_t[\|\mat X\vct\phi(\vct h_t)\|^2]$ for every centered unit contrast $\vct c$. The centered perturbation cancels from the mixture output at first order because its contributions sum to zero. For a single mode visible in $\vct d$, $\sqrt{\mathcal V}$ retains the growth or decay rate $\gamma$ but cannot distinguish $m$ from $-m$ at leading order. If the quadratic block-output coefficient is nonzero, the block-output displacement norm is proportional to $\mathcal V$ to leading order and has rate $2\gamma$.

Here the linear response of the mixture output vanishes on the entire centered space. If it vanishes only along the mode, other directions excited by the nonlinear update can contribute at quadratic order (\appref{app:finite-time-mode-control}).

We test the quadratic response at finite amplitude by varying the initial displacement along the balanced mode on the SmolLM2 source batch at fixed observation time (Sec.~\ref{sec:source-rates}). At equal learning rates and $\epsilon=\pm0.08$, halving $a_0$ reduces the relative discrepancy between the measured output rate and $2\gamma_s$ by a factor of about four on both sides of onset. This amplitude dependence is consistent with corrections from both the cubic term in the update and the quartic term in the output, which enter the relative error at order $a_0^2$ (\appref{app:contrast-expansion}).

At threshold, the balanced mode with $\beta_*>0$ relaxes algebraically (Sec.~\ref{sec:critical-relaxation}). A nonzero linear expert-output contrast then decays as $n^{-1/2}$ and a quadratic output as $n^{-1}$.

\subsection{Identical trajectories and different transverse stabilities}\label{sec:balanced-history}

\begin{figure*}
\includegraphics[width=\textwidth]{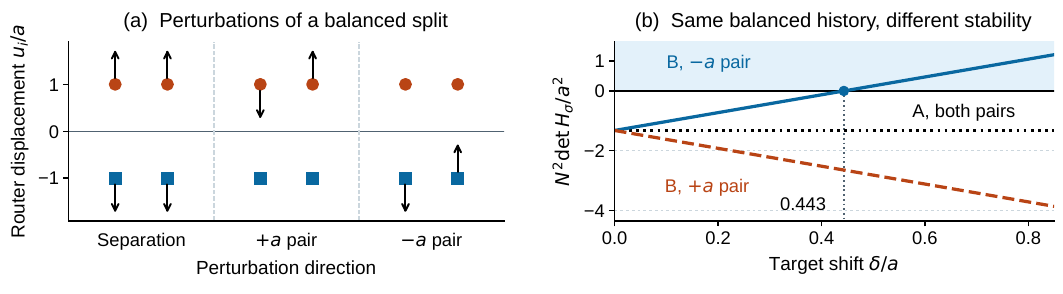}
\caption{Identical parameter trajectories and different instabilities. (a) Perturbations change the separation between pairs (left) or split one pair (center and right). Circles and squares denote router coefficients $+a$ and $-a$, respectively. (b) Both tasks use the input as the unshifted regression target. The target shift is $\pm\delta$ with equal probability in A and $+\delta$ in B. A negative determinant of the Hessian $\mat H_\sigma$ for opposite displacements within the pair identified by the sign of its router coefficient indicates instability [Eq.~\eqref{eq:group-determinant}]. Only the $-a$ pair in B (solid) becomes stable in the shaded region beyond $\delta/a\simeq0.443$. Here $N=4$, $N\mu=1$, $a=0.05$, and stationarity fixes the remaining parameters.}
\label{fig:secondary}
\end{figure*}

The individual expert outputs distinguish the two trajectories that give the same mixture output in Fig.~\ref{fig:hidden-differentiation}(b). Along a balanced split, even a complete record of the parameters and the full-batch mean loss can leave the stability of the two groups undetermined. Of the $N-1$ independent contrasts, one describes the separation between groups and the other $N-2$ describe differences within them [Fig.~\ref{fig:secondary}(a)]. A trajectory confined to the first contrast never probes the others.

Consider two tasks that differ only in the target distribution. In both, we use four experts with constant outputs $X_i$, logits $u_i h$, dense softmax routing, and no residual connection. With both parameter means fixed at zero, one pair shares $(X_i,u_i)=(b,a)$ and the other $(-b,-a)$. Both tasks use half the mean squared error and the same positive quadratic penalties of strengths $\mu$ on the $X_i$ and $\lambda$ on the $u_i$.

For each equiprobable input $h=\pm1$, task A assigns targets $h+\delta$ and $h-\delta$ with equal weights, whereas task B assigns $h+\delta$ twice. Writing $\E_h$ for the uniform input average, we obtain the difference between the mean task losses $L_{\mathrm A}$ and $L_{\mathrm B}$,
\begin{equation}
 L_{\mathrm{B}}-L_{\mathrm{A}}=-\delta\,\E_h[\mathcal F(h)-h].
\end{equation}
Changing the sign of $h$ exchanges the routing weights of the two pairs, whose outputs are opposite. The output is therefore odd, so the losses agree for every $a$ and $b$ [Eq.~\eqref{eq:balanced-history}]. Since exchanging the members of a pair leaves the loss invariant, the gradients projected onto the space of zero-mean displacements lie in the balanced subspace, where the two losses have identical derivatives. Full-batch gradient descent therefore yields identical parameter trajectories and mean losses in both tasks when the initial balanced state and the learning rate in each sector are the same. Individual residuals or a common shift of the expert outputs can distinguish the tasks (\appref{app:crossover}).

For the pair with $u_i=\sigma a$, $\sigma=\pm1$, let $\mat H_\sigma$ be the Hessian in the plane of expert and router differences between its members. At a stationary split, a negative determinant implies a growing mode at every positive step size. Since the expert curvature is positive, a positive determinant implies stability for sufficiently small steps. In Fig.~\ref{fig:secondary}(b) with $a>0$, both pairs are then unstable in A, whereas only the $+a$ pair is unstable in B over the shaded range.

\subsection{The interaction that selects the unstable group}\label{sec:secondary}

Equation~\eqref{eq:critical-amplitude} determines how the two groups separate and how that separation relaxes. By permutation symmetry, a stationary split on the balanced subspace is stationary in the full centered space. Its stability within each group depends on an interaction that is absent from the amplitude equation [Fig.~\ref{fig:secondary}(b)].

We return to the general setting of Sec.~\ref{sec:critical-relaxation} and allow any centered unit contrast in Eq.~\eqref{eq:formation-coordinates}. Each copy moves along the same critical internal direction, with signed amplitude $A_i=A c_i$. The balanced split corresponds to equal magnitudes and opposite signs in the two groups. For $N\ge3$, permutation symmetry allows a cubic contribution $R_3\sum_i A_i^3$ to the loss. Projecting its gradient onto the centered space subtracts the mean squared amplitude from each squared amplitude, up to a common factor. This gives the standard quadratic equivariant of the permutation group~\cite{arjevaniField2022equivariant}. Equal magnitudes make this gradient vanish on the balanced line. The transverse curvature, however, depends on the signs of the amplitudes.

To relate $R_3$ to the training signal at duplication, write $\vct w_X=\operatorname{vec}(\mat X_*)$ and denote the changes in logit and expert output per unit $A_i$ by $b_t=\vct w_U\trans\vct h_t$ and $\mat X_*\vct\phi(\vct h_t)$, respectively. Contracting this output change with the downstream gradient gives $q_t=\langle\vct\omega_t,\mat X_*\vct\phi(\vct h_t)\rangle$.

The linear and quadratic terms in the softmax expansion multiply the expert displacement to give quadratic and cubic output changes. The mean squared logit change in the quadratic term cancels because the expert displacements sum to zero. Since the output starts at second order, the downstream loss Hessian first contributes at fourth order. Contracting with the downstream gradient at threshold gives [Eq.~\eqref{eq:mixed-hessian-explicit} and \appref{app:angles}]
\begin{equation}
 \frac{1}{N}\sum_t q_t b_t=-1,\qquad
 R_3=\frac{1}{2N}\sum_t q_t b_t^2 .\label{eq:full-centered-cubic-b}
\end{equation}
In the normalization of Eq.~\eqref{eq:modal-response-times}, the first sum enters the curvature twice and cancels the two unit sector contributions. The second sum weights the same training signal by the square of the logit change, so a contribution that cancels from the first sum can survive in $R_3$. Reversing the critical direction changes the signs of both $R_3$ and $A$, leaving their product invariant.

To probe the cubic interaction, choose centered unit contrasts $\vct t_\pm$ confined to the positive and negative halves of the balanced contrast, respectively. Let $L_\pm(\theta)$ be the loss at $\vct c^{\mathrm b}\cos\theta+\vct t_\pm\sin\theta$. Both rotations preserve $\mathcal V$ at fixed $(\mat X,\vct u)$ because the contrast remains centered and of unit length (Sec.~\ref{sec:generic-local}). When $R_3\ne0$, differentiating the sum of cubes twice along each rotation weights the squared perturbations by the signed amplitude of their group. The two angular curvatures thus receive opposite contributions. At fourth order the downstream cost is independent of orientation and routing shifts both curvatures equally. Near onset on the stationary branch we find (\appref{app:angles})
\begin{equation}
 L_\pm''(0)=\pm\frac{6R_3}{\sqrt N}A^3-\beta_{\mathrm r}A^4+\order(A^5).
\label{eq:balanced-angular-curvature}
\end{equation}
For fixed nonzero $R_3$ and sufficiently small nonzero $A$, the two angular curvatures have opposite signs independently of the update rule. To count the growing modes on the supercritical branch ($\beta_*>0$), assume a single critical internal channel with all other internal multipliers strictly inside the unit circle at onset. By permutation symmetry the $N/2-1$ critical modes within each group have the same rate.

At a stationary split, dividing the angular curvature by the squared kinetic length $T_*A^2+\order(A^4)$ determines a trial stiffness. A negative value certifies instability, whereas a positive value tests only one direction. The remaining internal modes have stiffnesses bounded away from zero at onset and couple to the trial direction with strength $\order(A)$. Hence the Schur complement contributes a nonpositive correction of size $\order(A^2)$ [Eq.~\eqref{eq:transverse-stiffness}]. For fixed $R_3\ne0$, the terms of order $|A|$ determine the signs irrespective of the quartic correction. The unstable group has the sign opposite to that of $R_3 A$.

For a nonzero cubic coefficient we recover the scaling derived by Arjevani and Field for the supercritical balanced branch of a permutation-equivariant vector field~\cite{arjevaniField2022equivariant}. The transverse and longitudinal rates scale as $|A|$ and $A^2$, respectively. The index $N/2$ in that analysis counts stable directions among the $N-1$ contrasts, leaving $N/2-1$ growing modes.

For $R_3=0$ the quadratic term in the amplitude update vanishes at threshold for all centered critical amplitudes. If $\beta_*,\beta_{\mathrm r}>0$, the routing contribution $-\beta_{\mathrm r}A^4$ makes both angular curvatures negative near onset, even before the other internal modes relax [Eq.~\eqref{eq:balanced-angular-curvature}].

The noncritical multipliers remain inside the unit circle by continuity. For fixed threshold coefficients the number of growing modes is therefore
\begin{equation}
 \nu_-=
 \begin{cases}
 N/2-1,&R_3\ne0,\\
 N-2,&R_3=0.
 \end{cases}
 \label{eq:balanced-index}
\end{equation}

For fixed $R_3\ne0$, the transverse growth rate $\gamma_\perp$ scales as $\sqrt{\epsilon_s}$, whereas the magnitude of the longitudinal decay rate $\gamma_\parallel$ scales as $\epsilon_s$. Dividing the magnitude of the cubic angular curvature by the squared kinetic length gives the leading transverse rate. Differentiating Eq.~\eqref{eq:critical-amplitude} at the stationary amplitude gives a longitudinal decay rate twice the linear growth rate at duplication to leading order. The common time scale cancels in the ratio, giving [Eq.~\eqref{eq:balanced-transverse-rates}]
\begin{equation}
 \frac{\gamma_\perp}{|\gamma_\parallel|}
 =\frac{3|R_3|}{\sqrt{N\beta_*\epsilon_s}}+\order(1).
 \label{eq:rate-ratio}
\end{equation}

\subsection{The missing component of the training signal}

For the tasks in Fig.~\ref{fig:secondary}, the two sums in Eq.~\eqref{eq:full-centered-cubic-b} distinguish the odd and even parts of the training signal.

After averaging over the two targets at each input, $q_t$ is odd in $h$ in task A and acquires a constant shift in task B. Since $b_t$ is odd, the shift cancels in $\sum_t q_t b_t$ but contributes to $\sum_t q_t b_t^2$. Thus $R_3$ vanishes in A and is nonzero in B for $\delta\ne0$. For fixed $\delta\ne0$ and a stationary split sufficiently close to onset, Eq.~\eqref{eq:balanced-index} gives two unstable groups in A and only one in B.

In task B the $-a$ pair regains stability as $\delta$ increases through the crossing in Fig.~\ref{fig:secondary}(b), provided all positive kinetic stiffnesses remain below two. For any fixed $N\mu>0$, the crossing occurs at $\delta=4a/9+\order(a^3)$ as $a\to0^+$ (\appref{app:crossover}). The interval in which both pairs are unstable thus shrinks linearly with $a$. In this crossover regime, $\delta$ is proportional to $a$, so the cubic and quartic terms in the loss contribute at the same order to the transverse curvature.

\subsection{Measuring the cubic interaction in SmolLM2}

\begin{figure*}
\includegraphics[width=\textwidth]{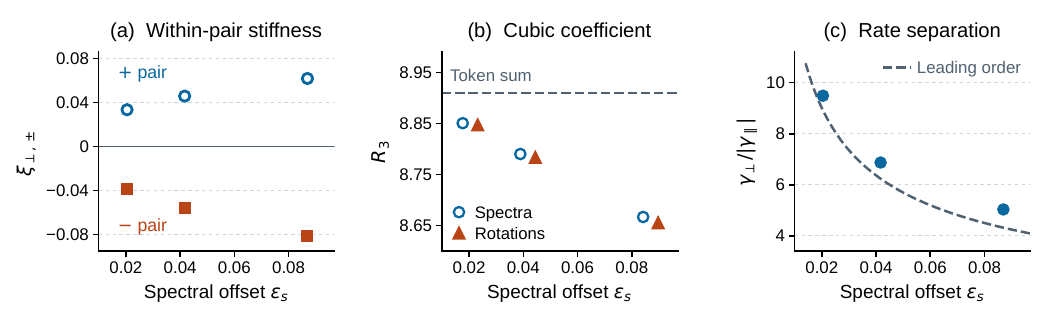}
\caption{Tests of the cubic interaction ($R_3\ne0$) in the replicated SmolLM2 layer at spectral offsets $\epsilon_s=\epsilon/(1-\epsilon)$. (a) The smallest transverse stiffness $\xi_{\perp,\pm}$ in each pair is positive in the $+$ pair (circles) and negative in the $-$ pair (squares). (b) Estimates of $R_3$ from the two stiffnesses (circles) and from loss changes under rotations within each pair (triangles). Symbols at the same offset are displaced horizontally for clarity. Both estimates use the same stationary amplitudes. The dashed line gives the token sum at duplication [Eq.~\eqref{eq:full-centered-cubic-b}]. (c) Points show the ratio $\gamma_\perp/|\gamma_\parallel|$ of the transverse growth rate to the longitudinal decay rate with the longitudinal rate estimated by projecting the Hessian onto a Lanczos subspace. The dashed curve shows the leading term of Eq.~\eqref{eq:rate-ratio} for $N=4$ with both coefficients evaluated at duplication.}
\label{fig:split-rates}
\end{figure*}

To test whether the cubic interaction selects the unstable pair at finite separation on the SmolLM2 source batch (Sec.~\ref{sec:source-rates}), we label the pairs by the signs in Eq.~\eqref{eq:balanced-contrast} and orient the critical direction so that $A>0$ (\appref{app:split-data}). At duplication the token sums give $R_3\simeq8.910$, $\beta_{\mathrm r}\simeq108.44$, and $\beta_*\simeq110.21$. Since $R_3 A>0$, Eqs.~\eqref{eq:balanced-angular-curvature} and~\eqref{eq:balanced-index} predict one growing transverse mode in the negative half near onset. The transverse spectra at the stationary splits confirm this selection at $\epsilon=0.02,0.04,0.08$ [Fig.~\ref{fig:split-rates}(a)].

The difference between groups isolates the cubic interaction in two observables. In the lowest transverse stiffnesses it cancels the common quadratic shift, leaving a term linear in the amplitude. In the angular curvatures at fixed expert-output variance it cancels the common quartic shift, leaving a cubic term. Equation~\eqref{eq:balanced-angular-curvature} fixes both prefactors once the kinetic length is taken into account. Both estimates of the signed cubic coefficient have errors of order $A^2$ [Eqs.~\eqref{eq:cubic-from-spectrum} and~\eqref{eq:cubic-from-rotation}].

At the narrowest split in SmolLM2, the spectral and angular estimates differ from the token sum by less than $1\%$ [Fig.~\ref{fig:split-rates}(b)]. In particular, the loss under rotations reveals the sign and strength of the interaction even though the expert-output variance is held fixed.

The transverse growth rate exceeds the longitudinal relaxation rate by a factor of about five even at the widest split and by more than nine at the narrowest [Fig.~\ref{fig:split-rates}(c)]. The leading term of Eq.~\eqref{eq:rate-ratio} underestimates this separation of time scales most strongly at the widest split, where the longitudinal rate has the larger relative correction (\appref{app:split-data}).

\section{Implications for training MoE models}\label{sec:training}

Differences between experts within a run measure differentiation, whereas the separation of nearby runs with matched batches and random draws probes stability. This separation can grow even as the training loss decreases. Table~\ref{tab:diagnostics} in \appref{app:partial-copy-realizability} summarizes the diagnostics proposed for a single layer.

\subsection{Isolating the effect of the router}\label{sec:feedback}

Consider a split that preserves the parent weight on every token. For two copies with equal mean weights and a fixed absolute logit gap, the entropy of the routing distribution conditional on choosing one of the copies is the same on every token. The copies can nevertheless receive different gradients. We assign a sign to each token contribution to the parent gradient according to which copy the router favors. The share difference then has fixed magnitude, so Eq.~\eqref{eq:partial-copy-response-exact} implies that the norm of the signed sum ranks feasible splits by their initial task gradient difference (\appref{app:seed}).

Perturbing the router before the forward pass can change the current expert gradient. With fixed block-diagonal mobility, withholding the first router step leaves the simultaneous expert step unchanged. We therefore compare the next expert task gradients at matched expert coordinates in two otherwise identical runs, one with and one without the first router step. For unchanged assignments the leading difference measures the mixed response. If the selected experts change, a second evaluation with the old assignments separates the effects of reweighting and reselection (\appref{app:withhold}).

For AdamW, the parameter update also depends on the gradient moments and decoupled weight decay~\cite{loshchilov2019decoupled}. Equation~\eqref{eq:frozen-router-response} can be tested by comparing the raw task gradients at matched expert coordinates before clipping.

\subsection{From trajectory prediction to step-size limits}\label{sec:rates-training}

At duplication the instability sets in when a mode loses its restoring force, whereas in a trained layer with positive curvature the upper stability boundary of Sec.~\ref{sec:critical-dynamics} limits the step size. Since short-term distances between trajectories depend on the modes excited by the initial perturbations, an approximation that predicts these distances accurately may still miss the onset of alternating growth in the stiffest mode. We compare the two predictions in a pretrained sparse layer, defining the local step limit by freezing the update Jacobian at the checkpoint.

Even when expert assignments are fixed, changes in the routing weights can couple the two sectors. In the last OLMoE-1B-7B block~\cite{muennighoff2024olmoe}, we retain the eight expert indices selected for each token at the checkpoint and recompute their softmax weights without renormalization. We vary only the scales of expert down projections and router rows, using the same six patterns of fractional change for each sector. This defines twelve radial coordinates [Eq.~\eqref{eq:matched-radial-chart}]. The learning rates below refer to gradient descent in these coordinates.

On 224 documents we combine next-token cross-entropy with a load-balancing loss, omitting the pretraining router $z$-loss [Eq.~\eqref{eq:diagnostic-loss}]. The initial Hessian $\mat H_0$ is positive definite in the radial subspace. Its softest and hardest directions in restoring coordinates, the leading reflected pair $\vct v_\pm$ [Eq.~\eqref{eq:reflected-directions}], supply the four signed probes of Sec.~\ref{sec:four-probes}. For two initial amplitudes we measure the Euclidean distance from the unperturbed trajectory after six gradient steps at $\eta\simeq0.111$.

The \emph{perturbation retention} is this distance divided by its initial value. Independent evolution would give equal RMS retentions for the two pairs. The measured RMS retentions of the soft and hard pairs are $94.59\%$ and $67.11\%$. The absolute difference of these retentions divided by their sum gives the minimum worst-case relative distance error for separate maps, $17.0\%$ at each amplitude [Eq.~\eqref{eq:separable-retention-error-bound}].

To isolate the effect of the directional structure of the coupling, we construct a scalar model from the full projected Hessian $\mat H=\mat H_0$ in the twelve radial coordinates. We retain both diagonal blocks and replace the normalized mixed block by $\alpha\Id$ in the paired bases, choosing $\alpha$ to minimize the Frobenius error (\appref{app:olmoe}).

\begin{figure*}
\includegraphics[width=\textwidth]{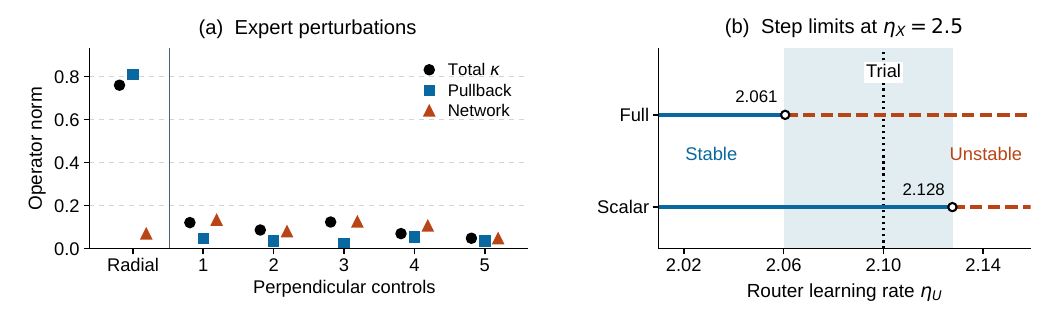}
\caption{Directional tests in the last OLMoE layer at fixed support. (a) Operator norms of the normalized mixed block and its two contributions in Eq.~\eqref{eq:jet-hessian-decomposition}. Pullback and network denote the contributions from the linearized output and the network curvature, respectively. In each subspace the same diagonal Hessian blocks normalize all three matrices. The norms need not add. (b) In the radial subspace, the full and scalar models predict different upper limits for $\eta_U$. Shading marks the difference between the two limits. At $(\eta_X,\eta_U)=(2.5,2.10)$ the frozen updates predict alternating growth with full coupling and decay with scalar coupling.}
\label{fig:radial-steps}
\end{figure*}

The scalar model predicts the eight endpoint distances with a maximum relative error of $2.12\%$, well below the $17.0\%$ lower bound for separate maps (Table~\ref{tab:retention} in \appref{app:olmoe}). These distances detect coupling, yet most of the difference between the two pairs survives the scalar approximation.

We rotate the expert perturbations while preserving their Gram matrix and holding the router directions fixed. In all five rotations the normalized coupling weakens. In the block-output coordinates of Sec.~\ref{sec:model}, network curvature then contributes more than the linearized output, reversing their order in the radial subspace [Fig.~\ref{fig:radial-steps}(a) and \appref{app:directional}].

Since $\alpha$ is the mean diagonal entry of $\mat K$ in the paired bases, $|\alpha|\le\kappa$. The scalar fit therefore preserves or increases the restoring margin. The upper step limit depends on how the coupling aligns with the principal directions of the sector Hessians (\appref{app:upper-boundary}). With identity preconditioners and $\eta_X=2.5$, the largest kinetic stiffness reaches two [Eq.~\eqref{eq:joint-step-criterion}] at router learning rate $\eta_U=2.061$ in the full model and $2.128$ in the scalar model [Fig.~\ref{fig:radial-steps}(b)].

At $\eta_U=2.10$ both blocks are stable in isolation, with maximum kinetic stiffnesses of $1.05$ and $1.37$. The largest joint stiffness is $2.022$ with full coupling but $1.984$ under the scalar approximation. The two frozen models thus predict alternating growth and alternating decay, respectively.

A single direction with a Rayleigh quotient above two suffices to rule out a proposed pair of learning rates. Once a nonzero trial direction is available, its squared kinetic length and one Hessian--vector product~\cite{pearlmutter1994hessian} give the quotient. In a large parameter space this gives a matrix-free test of any direction supplied by an approximate model. Here we use the stiffest mode $\vct w$ of the scalar model [Eq.~\eqref{eq:kinetic-mode}], normalized to unit Euclidean length in radial coordinates. Evaluating its curvature with the full projected Hessian gives
\begin{equation}
\frac{\vct w\trans\mat H\vct w}{\vct w\trans\mat\Gamma^{-1}\vct w}
\simeq 2.021>2 .
\end{equation}
This excludes the proposed rates for the frozen update in the radial subspace. Strict linear stability requires all kinetic stiffnesses to lie in $(0,2)$.

To test how the bias depends on the sample and the directions probed, we vary the documents or the radial subspace, requiring the expert update to be stable in isolation at $\eta_X=2.5$. The scalar model overestimates the upper limit on $\eta_U$ in all eight configurations by $0.88\%$--$16.8\%$ (\appref{app:step-sensitivity}).

Along a moving trajectory the local step limit changes with the Hessian. At $\eta_U=2.00$ both frozen updates are initially stable, but the largest kinetic stiffness crosses two after one step on the same batch. For two runs started with opposite perturbations along $\vct w$, the signed projection of their separation onto $\vct w$ in the kinetic metric reaches $1.15$ times its initial value after two steps. Linearization along the moving reference trajectory reproduces this growth, whereas freezing the initial Jacobian predicts a factor of $0.930$ (\appref{app:directional}).

\section{Discussion}\label{sec:discussion}

In this work, we have developed an effective local theory of collective learning in MoEs. We show that the evolution of a collective mode need not reveal the interactions that control its stability. Near onset, the expert and router response times enter the leading amplitude equation for a balanced split through their sum, which fixes the effective mobility. A cubic interaction derived from the microscopic training signal drops out of this equation by symmetry yet can dominate the transverse response. In training, even a weakly excited mode can set the local upper limit on the learning rates.

Several questions remain open. In deriving the amplitude equation, we restricted the dynamics to a balanced split. It is natural to ask whether nonlinear competition among the growing modes selects the number and relative sizes of the groups once this restriction is lifted.

The modes that compete for growth may themselves change from batch to batch. Since each batch acts on the perturbation left by the preceding one, it remains to determine when stability under gradient descent on the average loss implies decay as the batches and routing assignments change.

With AdamW, each update also depends on the history of the gradients. Extending the theory of critical slowing down to this setting raises the question of whether the dynamics of the gradient moments can be absorbed into the response times of the experts and the router or whether some moments must be retained as independent slow variables.

A further source of feedback arises when several MoE layers are trained together. A perturbation of one layer can alter the update of a downstream layer and hence the gradient subsequently propagated back to the first. Can this feedback destabilize a network in which each layer is stable with the others held fixed?

Finally, a difference in expert outputs need not imply useful specialization. Can the modes that grow soon after duplication predict whether the router will learn to direct previously unseen inputs to the experts best suited to them?

\section*{Code and data availability}

The code and data supporting the findings of this article are available in the GitHub repository~\cite{project1release}.

\begin{acknowledgments}
We thank Mingxing Luo for valuable comments and discussions.

This research was supported by the National Natural Science Foundation of China under Grant No. 12475073, and by National Science Foundation of China under Grant No. 12547104. The author gratefully acknowledges the hospitality of the Korea Institute for Advanced Study, where a substantial part of this work was carried out.

During the preparation of this manuscript, the author made extensive use of AI to assist with literature search, code generation and debugging, as well as language and format editing. The author has thoroughly reviewed all AI-assisted outputs and takes full responsibility for the content of the manuscript.
\end{acknowledgments}

\appendix

\section{Mixed curvature at fixed output}\label{app:fixed-output}

In the prototype, states on the two coordinate axes have identical mixture outputs but different expert gradients. To identify the origin of this difference in a general block, we show how the mixed curvature governs both the response to reweighting and the stability of output-preserving directions.

\subsection{Output and gradient conventions}\label{app:conventions}

The mixture and the expert contrast weight the experts differently. Before selection, the router assigns softmax probabilities
\begin{equation}
p_i=\frac{\mathrm{e}^{g_i}}{\sum_{j=1}^N \mathrm{e}^{g_j}}.
\end{equation}
For any token-dependent quantity we use the uniform average
\begin{equation}
\E_t[A_t]=\frac{1}{M}\sum_{t=1}^{M} A_t.
\end{equation}

For the expert contrast, all experts contribute equally, including those with zero routing weight. Their mean output is
\begin{equation}
\overline{\vct f}(\vct h)=\frac{1}{N}\sum_{i=1}^{N}\vct f_i(\vct h).
\end{equation}
The normalized contrast used in Sec.~\ref{sec:block-output} is
\begin{equation}
\vct d=\frac{1}{\sqrt{NM}}\col_{i=1}^{N}\left(\col_{t=1}^{M}\left[\vct f_i(\vct h_t)-\overline{\vct f}(\vct h_t)\right]\right).
\label{eq:expert-contrast}
\end{equation}

For arbitrary targets in the expert output space, the ensemble ambiguity decomposition of Sec.~\ref{sec:block-output} gives the expected squared error of a uniformly chosen expert as the squared error of the mean output plus $\mathcal V$ after averaging over tokens.

To follow the contrast through a gradient step, we use the sector gradients and Hessian blocks of Secs.~\ref{sec:model} and~\ref{sec:formation},
\begin{equation}
\vct\zeta_A=\nabla_A L_{\mathrm{task}},
\end{equation}
and, for $A,B\in\{X,U\}$,
\begin{equation}
\mat H_{AB}=\nabla^2_{AB}L,\qquad \mat H_{AB}^{\mathrm{task}}=\nabla^2_{AB}L_{\mathrm{task}}.
\end{equation}

\subsection{Exchange of the two axes in the prototype}\label{app:prototype-axes}

In the prototype of Sec.~\ref{sec:prototype}, the mixture output vanishes on both axes, whereas the expert contrast vanishes only on the router axis. For $\mu>1/2$ the origin is a strict local minimum. Choosing $\eta=1/\mu$ makes the regularization term cancel the current coordinate at each step, so that the full nonlinear map exchanges the axes according to
\begin{equation}
(x,0)\mapsto\left(0,\frac{\eta x}{2}\right),\quad
(0,u)\mapsto\left(\frac{\eta\tanh u}{2},0\right).
\label{eq:prototype-axis-exchange}
\end{equation}
Since $0<|\tanh u|<|u|$ for $u\ne0$ and $\eta/2<1$, the trajectories starting at $(a,0)$ and $(0,a)$ with $a\ne0$ alternate between the axes and converge to the origin without reaching it in finitely many steps. At every step, the two trajectories have identical mixture outputs, task losses, and mean routing weights, yet the expert-output variance $\mathcal V=x^2$ vanishes on odd steps for the first trajectory and on even steps for the second [Fig.~\ref{fig:hidden-differentiation}(b)].

\subsection{Mixed curvature and the response of expert outputs}\label{app:gradient-response}

In a general block, a router displacement can change both the routing weights and the downstream gradient. Let $\mat H_\ell=\nabla^2_{\widetilde{\bm{\mathcal F}}}\ell$ denote the downstream loss Hessian and $\mat J_{\widetilde{\bm{\mathcal F}},A}$ the stacked output Jacobian in sector $A$. Differentiating the expert task gradient along a router displacement $\vct w$ yields
\begin{equation}
\begin{aligned}
\mat H_{XU}^{\mathrm{task}}\vct w
={}&\sum_{t,i}[(\nabla_U\mathcal G_i(\vct h_t))\trans\vct w]\,
(\mat J_{\vct f_i,X}(\vct h_t))\trans\vct\omega_t\\
&+\mat J_{\widetilde{\bm{\mathcal F}},X}\trans\mat H_\ell\mat J_{\widetilde{\bm{\mathcal F}},U}\vct w .
\end{aligned}
\label{eq:general-mixed-action}
\end{equation}
The second term can transmit an output change at one token to gradients at other positions. When the displacement preserves the stacked output to first order, only the redistribution of the training signal remains.

The same two contributions enter the full Hessian. Let $\mat J_{\widetilde{\bm{\mathcal F}}}=[\mat J_{\widetilde{\bm{\mathcal F}},X}\;\mat J_{\widetilde{\bm{\mathcal F}},U}]$ denote the stacked Jacobian and write the Hessian of each output component with respect to $\vct z$ as $\mat H_{[\widetilde{\bm{\mathcal F}}]_r}$. The total Hessian is
\begin{equation}
\mat H=\mat J_{\widetilde{\bm{\mathcal F}}}\trans\mat H_\ell\mat J_{\widetilde{\bm{\mathcal F}}}
+\sum_{r=1}^{Md_h}[\vct\omega]_r\mat H_{[\widetilde{\bm{\mathcal F}}]_r}+\mat H^{\mathrm{aux}}.
\label{eq:jet-hessian-decomposition}
\end{equation}
The first term gives the task curvature for a linearized block output. The second term, the network curvature, depends on the second derivatives of the block output. In the mixed response of Eq.~\eqref{eq:general-mixed-action}, network curvature gives the redistribution term and the linearized output determines the change in the downstream gradient. Even at task stationarity, where $\vct\omega$ is orthogonal to every first-order output variation, its contraction with the second variation can be nonzero. In Eq.~\eqref{eq:prototype-local-cost} the output Jacobian vanishes at the origin, so the $xu$ term arises entirely from network curvature.

One gradient step converts this coupling into a change of expert outputs. Let $\vct x_+(\vct x,\vct u)$ denote the expert coordinates after one simultaneous step and $\mat J_{\vct d,X}$ the Jacobian of the expert-output contrast with respect to $\vct x$. At fixed initial expert coordinates and fixed block-diagonal mobility, the response of the updated contrast to the initial router state is
\begin{equation}
\mat J_{\vct d\circ\vct x_+,U}=
-\mat J_{\vct d,X}(\vct x_+)\mat\Gamma_X\mat H_{XU}(\vct x,\vct u).
\label{eq:functional-contrast-response}
\end{equation}

The mixed block acts at the initial state, whereas $\mat J_{\vct d,X}$ converts the induced parameter step into output differences at the updated state. Common output shifts cancel in $\vct d$, and only the component of $\delta\vct d$ along the current contrast contributes to $\delta\mathcal V=2\langle\vct d,\delta\vct d\rangle$.

\subsection{Output coordinates and the mixed response}\label{app:local-mechanics-bridge}

The mixed block in Eq.~\eqref{eq:functional-contrast-response} is independent of the choice of output coordinates, although its two task contributions can change. Embed the expert and router displacements $\vct v,\vct w$ in the joint space by setting the other component to zero. Let $p,j$ be the first two terms of Eq.~\eqref{eq:jet-hessian-decomposition} evaluated on this pair. Under a smooth, locally invertible change of output variables $\vct y=\psi(\widetilde{\bm{\mathcal F}})$ with $\widetilde\ell=\ell\circ\psi^{-1}$, the chain rule adds to $j$ the term
\begin{equation}
Q=\bigl\langle\nabla_{\vct y}\widetilde\ell,
\nabla^2\psi[\mat J_{\widetilde{\bm{\mathcal F}}}\vct v,\mat J_{\widetilde{\bm{\mathcal F}}}\vct w]\bigr\rangle.
\end{equation}
The composite task loss is unchanged, so
\begin{equation}
 \widetilde j=j+Q,\qquad \widetilde p=p-Q.
\end{equation}
If either direction lies in $\ker\mat J_{\widetilde{\bm{\mathcal F}}}$, the linearized output contributes zero in both sets of variables and $Q$ vanishes. The mixed task response then comes entirely from network curvature in either description.

\subsection{Curvature along output-preserving directions}\label{app:axes}

First-order cancellation leaves open the sign of the network curvature. Exact output conservation gives a stronger constraint. Let the parameters $\vct z(s)$ vary smoothly at fixed block output, with nonzero first derivative at $s=0$. Differentiating the task loss twice gives
\begin{equation}
0=\frac{\dd^2 L_{\mathrm{task}}}{\dd s^2}
=\dot{\vct z}\trans\mat H^{\mathrm{task}}\dot{\vct z}
+\langle\nabla L_{\mathrm{task}},\ddot{\vct z}\rangle .
\end{equation}
At a stationary point of the task loss, the last term vanishes, so the initial direction has zero task curvature. If a second direction has curvature $d$ and the mixed entry is $c$, the Hessian restricted to these two directions has determinant
\begin{equation}
 \det\begin{pmatrix} d & c\\ c & 0 \end{pmatrix}=-c^2 .
 \label{eq:accessible-saddle}
\end{equation}
Any realizable $c\ne0$ thus guarantees a saddle of the task loss, although auxiliary curvature can still stabilize the total loss.

If the output remains constant as either sector varies alone, differentiating the task loss twice within each sector gives $\mat H_X^{\mathrm{task}}=\mat H_U^{\mathrm{task}}=0$, so only the mixed task block can survive at the origin.

\subsection{Null spaces and sector elimination}\label{app:mixed-hessian-general}
The same determinant test extends the stability criterion of Sec.~\ref{sec:block-stability} to singular sector Hessians. Suppose $\mat H_X,\mat H_U\succeq0$. If a sector Hessian is singular, positive semidefiniteness of the joint Hessian requires the corresponding off-diagonal block to annihilate its null space~\cite{albert1969pseudoinverses}. Otherwise a null direction and a coupled direction in the other sector give a negative two-dimensional determinant. When both null spaces decouple, restricting to their orthogonal complements recovers the positive-block test in Sec.~\ref{sec:block-stability}. If both diagonal blocks vanish, each nonzero singular value of the mixed block generates a pair of eigenvalues of opposite sign and equal magnitude.

For $\mat H_U=0$ and $\mat H_{UX}\ne0$, the null-space condition implies that the joint matrix is indefinite. If $\mat H_X\succ0$, completing the square leaves the router Schur complement $-\mat H_{UX}\mat H_X^{-1}\mat H_{UX}\trans$, with negative index $\operatorname{rank}\mat H_{UX}$.

\subsection{Changes of coordinates and mobility}\label{app:coordinate-mobility}

The sign of the curvature can also depend on the choice of parameter coordinates away from stationarity. Consider a smooth map $\vct z=\vct z(\vct y)$ with invertible Jacobian. The chain rule gives
\begin{equation}
\nabla^2_{\vct y} L
=\mat J_{\vct z,\vct y}\trans(\nabla^2_{\vct z}L)\mat J_{\vct z,\vct y}
+\sum_a \frac{\partial L}{\partial z_a}\,\nabla^2_{\vct y} z_a.
\label{eq:hessian-coordinate-transform}
\end{equation}
At stationarity or for affine transformations, only the congruence term remains. Under an invertible blockwise affine change with sector Jacobians $\mat J_A$ and $\mat H_A\succ0$, the sector Hessian becomes $\mat H_A'=\mat J_A\trans\mat H_A\mat J_A$. The matrix $\mat O_A=\mat H_A^{1/2}\mat J_A(\mat H_A')^{-1/2}$ is therefore orthogonal, so $\mat K'=\mat O_U\trans\mat K\mat O_X$ preserves all singular values of $\mat K$. Away from stationarity, the gradient generally contributes to the transformed Hessian under a nonlinear reparameterization.

Conjugating the linearized update preserves fixed-point multipliers, and for an affine change the exact discrete trajectories are preserved by transforming the mobility as
\begin{equation}
\mat{\Gamma}'=\mat J_{\vct z,\vct y}^{-1}\mat{\Gamma}\mat J_{\vct z,\vct y}^{-\mathrm T}.
\end{equation}

For a nonlinear change this transformation at a stationary point suffices for the linearized update. Away from the fixed point, transforming a finite step also involves higher derivatives of the coordinate map.

\subsection{Uniform duplication and permutation symmetry}\label{app:contrast-pairing}

The centered displacements in Eq.~\eqref{eq:formation-coordinates} give a family of exact output-preserving axes. For dense softmax routing, set $\upsilon=\vct u\trans\vct h$. The routing-weighted mean of the coefficients $c_i$ is
\begin{equation}
\Psi_{\vct c}(\upsilon)
=\frac{\dd}{\dd\upsilon}\log\sum_{i=1}^{N}\mathrm{e}^{c_i\upsilon}.
\label{eq:bilinear-b}
\end{equation}
At input $\vct h$ the change from the reference output $\mat V^0\vct\phi(\vct h)+\bm{\mathcal F}_{\mathrm{res}}(\vct h)$ factorizes exactly,
\begin{equation}
\Delta\bm{\mathcal F}(\vct h;\mat X,\vct u)
=\mat X\vct\phi(\vct h)\,\Psi_{\vct c}(\vct u\trans\vct h).
\label{eq:bilinear}
\end{equation}

Since $\Psi_{\vct c}(0)=0$, both coordinate axes preserve the output. At uniform routing, $\Psi_{\vct c}'(0)=\operatorname{Var}(c_i)=1/N$ for a unit contrast. This gives the bilinear term in Sec.~\ref{sec:formation}.

The coefficient of the bilinear term is the same for every centered unit contrast. This degeneracy follows from invariance under simultaneous permutations of the experts and router rows. At a symmetric reference, averaging a displacement over permutations preserves the first-order output change. Since this average vanishes for every zero-sum displacement, so does the output change. Differentiating the permutation invariance of the task loss twice at this reference shows that the mixed Hessian block is invariant under simultaneous permutations of the two sectors. To separate common motion from relative motion, write
\begin{equation}
\R^N=\operatorname{span}(\vct1_N)\oplus\mathcal C,\quad \mathcal C=\{\vct c\in\R^N:\vct1_N\trans\vct c=0\},
\end{equation}
where $\vct1_N=(1,\ldots,1)\trans\in\R^N$. On the relative spaces $\mathcal C\otimes E_X$ and $\mathcal C\otimes E_U$, with internal expert and router spaces $E_X,E_U$, Schur's lemma applied to the absolutely irreducible standard representation $\mathcal C$ gives an internal block $\mat B_{\mathrm{int}}$ such that
\begin{equation}
\mat H_{UX}^{\mathrm{task}}=\Id_{\mathcal C}\otimes\mat B_{\mathrm{int}}.\label{eq:permutation-pairing}
\end{equation}
Thus orthogonal contrasts do not couple at quadratic order, and each internal channel occurs in $N-1$ independent contrasts. An equivariant update commutes with these permutations and thus preserves an exactly symmetric initial state.

This symmetry argument guarantees only first-order cancellation. Directions in $\ker\mat J_{\widetilde{\bm{\mathcal F}}}(0)$ preserve the output to first order but can have nonzero second derivatives within a sector. For the perturbations in Eq.~\eqref{eq:formation-coordinates}, the output is constant along both axes, so only the mixed task block can survive at the origin (\appref{app:axes}).

\subsection{Fixed support in sparse routing}\label{sec:sparse-channels}\label{app:weight-jacobian}

Sparse selection restricts which copies can exchange weight. Normalization determines how they do so. In token-choice top-$k$ routing, let $I_i\in\{0,1\}$ indicate whether expert $i$ has one of the $k$ highest selection scores. These scores may differ from the logits used for weighting. If no selected tokens are dropped, the routing weights are
\begin{equation}
\mathcal G_i=\begin{cases}
I_i p_i & \text{without renormalization},\\
\frac{I_i p_i}{\sum_j I_j p_j} & \text{with renormalization}.
\end{cases}
\label{eq:sparse-weights}
\end{equation}
When the selection scores are the router logits, these two conventions correspond to applying the softmax before and after selection, respectively. On a finite sample, a strict gap at each selection cutoff keeps the assignments and hence the selection frequencies $\E_t[I_i(\vct h_t)]$ fixed under sufficiently small perturbations, although the mean routing weights $\E_t[\mathcal G_i(\vct h_t)]$ can vary. The Switch load-balancing loss couples the selection frequency to the mean softmax probability before selection~\cite{fedus2022switch}. While the assignments remain fixed, parameters used only for selection have no effect on the task loss.

The response to a change in logits depends on whether the selected weights are renormalized. With renormalized top-$1$ routing, the selected weight is identically one on a fixed support. The mixed task curvature therefore vanishes, although experts assigned different tokens can receive different task gradients even if no token changes its assignment. In Switch routing, the selected weight remains the original softmax probability, so a mixed response is possible even for top-$1$.

Restrictions on which experts can be selected together can lift the degeneracy of dense routing. For example, suppose the router selects one of two fixed pairs on each token. Even at equal loads, the router can reweight the members of the selected pair, whereas a common logit shift cancels under renormalization.

The derivative entering Eq.~\eqref{eq:general-mixed-action} makes this distinction explicit. With $\vct g=\col_{i=1}^N g_i$, $\bm{\mathcal G}=\col_{i=1}^{N}\mathcal G_i$, and $\vct p=\col_{i=1}^{N}p_i$, define the Jacobian of the routing weights with respect to the logits by $[\mat J_{\bm{\mathcal G},\vct g}]_{ij}=\partial\mathcal G_i/\partial g_j$. Dense and renormalized top-$k$ routing yield
\begin{equation}
\mat J_{\bm{\mathcal G},\vct g}=\diag(\bm{\mathcal G})-\bm{\mathcal G}\bm{\mathcal G}\trans.
\end{equation}
For top-$k$ routing on a fixed support without renormalization,
\begin{equation}
\mat J_{\bm{\mathcal G},\vct g}=\diag(\bm{\mathcal G})-\bm{\mathcal G}\vct p\trans.
\end{equation}
In the second case even a change in an unselected logit can affect the selected weights through the softmax denominator.

\section{Routing constraints when splitting an expert}\label{app:partial-copy-realizability}

To isolate redistribution of the parent training signal, we hold the parent weight fixed on each token. Equal mean shares impose a separate constraint across tokens. We ask which redistributions a router can realize under these constraints and how the resulting gradient difference translates into motion. Withholding a router update probes the same mixed response even when the experts differ.

\subsection{Redistributing weights at fixed block output}\label{app:redistribution}

To isolate reweighting, consider two realizable routings at fixed expert parameters. If the weight changes $\Delta\mathcal G_i$ preserve the output on every token, then $\vct\omega$ remains unchanged and Eq.~\eqref{eq:sector-gradients-a} gives the exact gradient shift
\begin{equation}
\Delta\vct\zeta_X=\sum_{t,i}\Delta\mathcal G_i(\vct h_t)
(\mat J_{\vct f_i,X}(\vct h_t))\trans\vct\omega_t.
\end{equation}
When the routing weights sum to one on each token, $\sum_i\Delta\mathcal G_i(\vct h_t)=0$, so preserving the output requires an affine dependence among the expert outputs at every token where the weights change. A single router must realize these changes simultaneously across tokens.

Identical copies provide the required affine dependence on every token. For the two copies in Eq.~\eqref{eq:partial-copy-split}, the Jacobians coincide at duplication. Differentiating with respect to the parameters of each copy gives the task gradients
\begin{equation}
\vct\zeta_i=\nabla_{\vct W_i}L_{\mathrm{task}}=\E_t[\mathcal G_i(\vct h_t)\vct a_t].
\end{equation}
We normalize the parent weights to define the average
\begin{equation}
\E_*[A]=\frac{\E_t[\mathcal G_0(\vct h_t)A]}{\overline{\mathcal G}_0}.
\label{eq:parent-mean}
\end{equation}

Subtracting the two gradients gives Eq.~\eqref{eq:partial-copy-response-exact}. The remaining question is whether the prescribed shares can be realized without changing the weights of the other experts.

\subsection{Preserving the parent weight}

Let $g_0$ be the parent logit and $g_1,g_2$ the logits of its copies. For dense softmax routing with all other logits fixed, preserving the contribution of the parent expert to the denominator requires $\mathrm e^{g_1}+\mathrm e^{g_2}=\mathrm e^{g_0}$. Writing $2\delta g=g_1-g_2$, we obtain
\begin{equation}
g_{1,2}=g_0-\log(2\cosh\delta g)\pm\delta g,
\end{equation}
where the upper sign corresponds to copy 1 and $\varsigma=\tanh\delta g$. Taking $\delta g=\delta_0 r_t$ with $r_t=\pm1$ makes the common offset independent of the token. A bias-free linear router must represent both the offset and the signed difference as linear functions of its inputs. If another expert contributes to the denominator, replacing this offset by $-\log 2$ preserves the parent weight only through first order in $\delta g$.

Sparse selection imposes a further constraint on the logits. Suppose a feasible split leaves a positive gap between the last selected and first unselected scores on every token. Changing each selection score by less than half this gap preserves the support. Without renormalization, preserving the weights still requires accounting for unselected logits in the denominator [Eq.~\eqref{eq:sparse-weights}].

The common logit offset can matter even in a local stability calculation. Preserving the output only to first order need not give the zero curvature required in Eq.~\eqref{eq:accessible-saddle}. Take equiprobable $h=\pm1$, two copies with outputs $1\pm x+x^2$, and a third expert with zero output and logit zero. Compare copy logits $\pm uh-\log 2$ with $\pm uh-\log(2\cosh u)$. In both cases the two copies have equal mean weights. At $x=0$ their combined output is $\cosh u/(1+\cosh u)$ in the first case and $1/2$ in the second. For half the mean squared error with target $-(1+h)/2$, both losses are stationary at the origin. Their Hessians in $(x,u)$ are, respectively,
\begin{equation}
\begin{pmatrix}1&1/4\\1/4&1/4\end{pmatrix},
\qquad
\begin{pmatrix}1&1/4\\1/4&0\end{pmatrix}.
\label{eq:copy-axis-example}
\end{equation}
Although the two Hessians have the same mixed entry, the quadratic change in the total copy weight converts the saddle into a strict local minimum for the first choice of logits.

\begin{table*}
\caption{Diagnostics for a single MoE layer. Stability refers to the gradient update linearized at a checkpoint with fixed data, expert indices, parameter subspace, and block-diagonal preconditioner.}
\label{tab:diagnostics}
\begin{ruledtabular}
\begin{tabular}{p{0.18\textwidth}p{0.32\textwidth}p{0.42\textwidth}}
Training question & Controlled measurement & Interpretation for training\\
\hline
Which split gives a larger gradient difference? & Compare feasible splits of the parent routing weight between identical copies at equal mean weights and fixed absolute logit gap. & Sum the parent gradient contributions with opposite signs for tokens favoring different copies. A larger norm predicts a larger initial task-gradient difference (Sec.~\ref{sec:feedback}).\\
Does reselection matter? & After a router step, recompute expert task gradients with the old and new expert indices. & The difference isolates the effect of changing the selected experts at the updated router parameters.\\
Can the experts and router evolve independently? & Vary the signs of expert and router perturbations independently. Measure distances from the unperturbed endpoint. & Unequal sums of squared distances for matching and opposite signs exclude independent evolution [Eq.~\eqref{eq:separable-retention-error-bound}]. Equal sums are inconclusive (Sec.~\ref{sec:optimal-relaxation}).\\
Would smaller steps stop growth? & Track the signed amplitude of one growing mode as both learning rates decrease in proportion. & Smaller steps can suppress alternating growth due to overshoot. Growth without sign reversal indicates negative curvature and persists at a lower rate.\\
Has growth ceased on a new batch? & If the perturbation contracts, keep its router direction and vary the expert direction. & For positive curvature in each block, normalized coupling above one reveals a growing mode on the new batch (Sec.~\ref{sec:sample-mode}).\\
Can a group split further? & At a stationary split into two equal groups, perturb each group in turn at fixed expert-output variance. & Negative curvature along this rotation identifies an unstable group. A single positive measurement cannot establish stability (Sec.~\ref{sec:secondary}).\\
Can a learning-rate pair be ruled out? & For a trial direction $\vct w$, loss Hessian $\mat H$, and step matrix $\mat\Gamma$, evaluate $\vct w\trans\mat H\vct w/(\vct w\trans\mat\Gamma^{-1}\vct w)$. & A value above two implies overshoot. A negative value implies growth even at smaller steps. Strict stability requires the entire step-scaled Hessian spectrum in $(0,2)$.\\
\end{tabular}
\end{ruledtabular}
\end{table*}

\subsection{Equal mean shares and the gradient response}\label{app:share}

With the parent weight fixed, we now impose equal mean shares to first order. Fix the common parameters $\vct W_0$ and write $\vct W_1=\vct W_0+\vct x/\sqrt2$, $\vct W_2=\vct W_0-\vct x/\sqrt2$. The relative gradient is $\vct\zeta_X=(\vct\zeta_1-\vct\zeta_2)/\sqrt2$. Vary the router parameters smoothly through the equal split, preserving the parent weight pointwise and all other contributions. We use Eq.~\eqref{eq:parent-mean} on tokens of positive parent weight.

Let $\mathcal S$ be the space of attainable derivatives of the share difference $\delta\varsigma=(\nabla_U\varsigma(\cdot;0))\trans\vct w$ satisfying $\E_*[\delta\varsigma]=0$. In the parent-weighted inner product on tokens of positive weight, use the orthogonal projector $P_{\mathcal S}$ to project the centered gradient along a unit expert direction $\vct v$ onto this space,
\begin{equation}
 b=P_{\mathcal S}\left[t\mapsto
 \vct v\trans(\vct a_t-\E_*[\vct a_t])\right].
\end{equation}
Differentiating Eq.~\eqref{eq:partial-copy-response-exact} and using orthogonality yields
\begin{equation}
\vct v\trans\mat H_{XU}^{\mathrm{task}}(0)\vct w
 =\frac{\overline{\mathcal G}_0}{\sqrt2}\E_*[\delta\varsigma b].
\end{equation}
For $b\ne0$, choosing $\delta\varsigma=b$ gives a saddle by Eq.~\eqref{eq:accessible-saddle}. For $\|\delta\varsigma\|_*=1$, where $\|b\|_*^2=\E_*[b^2]$, Cauchy--Schwarz gives a maximum absolute response of $\overline{\mathcal G}_0\|b\|_*/\sqrt2$ along $\vct v$ whenever such variations exist. The maximizers are $\pm b/\|b\|_*$ when $b\ne0$.

The condition $\E_*[\delta\varsigma]=0$ enforces balance only to first order. Define $\bar\varsigma(\vct u)=\E_*[\varsigma(\vct h_t;\vct u)]$. If $\nabla_U\bar\varsigma(0)\ne0$, the implicit function theorem ensures that every direction orthogonal to $\nabla_U\bar\varsigma(0)$ is the initial direction of a smooth variation from the origin that preserves $\bar\varsigma=0$. When $\nabla_U\bar\varsigma(0)=0$, higher-order terms can isolate the balanced point. For two copies with $\varsigma=\tanh(uh)$ let $h=-1,2$ with parent-weighted probabilities $2/3,1/3$. Then $\bar\varsigma^{\prime}(0)=0$, yet exact balance requires $\tanh(2u)=2\tanh u$, hence $u=0$.

\subsection{Relative motion after a router perturbation}\label{app:seed}

The bound above fixes the norm of the share variation. To connect it to a router perturbation, consider first a fixed logit gap at constant parent weight. Activating both copies alongside the other $k-1$ selected experts requires at least $k+1$ experts per token routed to the parent.

Let $r_t=\pm1$ indicate the favored copy on token $t$. Conditional logits $\pm\delta_0 r_t$ with fixed $\delta_0>0$ and $\E_*[r_t]=0$ give equal mean routing weights and the same conditional entropy on each token. Since $\varsigma=r_t\tanh\delta_0$, Eq.~\eqref{eq:partial-copy-response-exact} gives $\vct\zeta_1-\vct\zeta_2=\overline{\mathcal G}_0\tanh\delta_0\,\E_*[r_t\vct a_t]$.

Interpreting the first relative step as a response to the router requires matched states and exchange-equivariant updates. With unequal copy mobilities $\mat\Gamma_1,\mat\Gamma_2$, even a common gradient $\vct q$ gives a step difference $(\mat\Gamma_2-\mat\Gamma_1)\vct q$.

To compare router changes of given parameter norm, we linearize the first expert step at equal shares. We vary the relative displacement $\vct x$ of the copies (\appref{app:share}), holding their mean parameters and all other experts fixed. We assume that the block-diagonal mobility preserves this decomposition and that $\nabla_X L_{\mathrm{aux}}(0,\delta\vct u)=\order(\|\delta\vct u\|^2)$ along the router perturbation, allowing quadratic restoration in $\vct x$. The relative task gradient vanishes at equal shares, so for a locally Lipschitz Hessian the initial relative step is
\begin{equation}
\Delta\vct x=-\mat{\Gamma}_X\mat H_{XU}^{\mathrm{task}}\delta\vct u+\order(\|\delta\vct u\|^2).
\label{eq:router-seed-kick}
\end{equation}

At fixed $\|\delta\vct u\|$, a leading right singular vector of $\mat\Gamma_X\mat H_{XU}^{\mathrm{task}}$ restricted to the space of admissible first-order router perturbations maximizes the first-order separation of expert parameters [Eq.~\eqref{eq:router-seed-kick}], provided the space is nonzero. For separation of expert outputs, the corresponding operator includes the additional left factor $\mat J_{\vct d,X}$ in relative coordinates, evaluated at the unperturbed updated state [Eq.~\eqref{eq:functional-contrast-response}]. Thus the two criteria can select different router directions at the same perturbation norm.

\subsection{Response to a withheld router update}\label{app:withhold}

A router perturbation before the forward pass can affect the current gradient. Withholding a simultaneous router update isolates its effect on the next gradient. Consider two runs in which only the first applies the router step $\delta\vct u$ from $\vct u_0$. With identical initial states, objectives, inputs, random draws, block-diagonal mobilities, and global gradient clipping factors (if used), both runs reach the same expert coordinates $\vct x_1$. We use the same batch for the next update in both runs. If the task loss is smooth and the selected experts for each token remain unchanged throughout the router step, the expert task gradients differ by
\begin{equation}
\begin{aligned}
 &\vct\zeta_X(\vct x_1,\vct u_0+\delta\vct u)-\vct\zeta_X(\vct x_1,\vct u_0)\\
 &=\mat H_{XU}^{\mathrm{task}}(\vct x_1,\vct u_0)\delta\vct u
 +\order(\|\delta\vct u\|^2).
\end{aligned}
\label{eq:frozen-router-response}
\end{equation}

Applying a fraction $a$ of the router step and dividing the gradient difference by $a$ recovers the mixed response with error $\order(a)$.

If the router step changes the selected experts, the gradient difference also contains a discrete contribution. Even a change of selection bias alone can produce this effect. To isolate the effect of reselection on learning, we compare expert gradients at $\vct x_1$.

Let $\vct\zeta_X(\vct u,\mathcal I)$ denote the expert task gradient for a prescribed support $\mathcal I=[I_i(\vct h_t)]_{i,t}\in\{0,1\}^{N\times M}$. With $\vct u_1=\vct u_0+\delta\vct u$ and $\mathcal I^{(j)}$ the support selected at $\vct u_j$, we obtain
\begin{equation}
\begin{aligned}
\Delta\vct\zeta_X={}&[\vct\zeta_X(\vct u_1,\mathcal I^{(0)})-\vct\zeta_X(\vct u_0,\mathcal I^{(0)})]\\
&+[\vct\zeta_X(\vct u_1,\mathcal I^{(1)})-\vct\zeta_X(\vct u_1,\mathcal I^{(0)})].
\end{aligned}
\end{equation}
The first term (reweighting) can be measured by recomputing the routing weights and downstream gradients with the new logits and the old assignments. Repeating the calculation with the new assignments isolates the second term (reselection). The contributions depend on intervention order and can partially cancel.

\section{Limits on prediction and relaxation}\label{app:limits}

The reflected directions have different curvatures but equal kinetic lengths. Probing each direction with both signs gives the same set of displacements in each sector. These facts link prediction to relaxation in Eq.~\eqref{eq:separate-gradient-minimax} and give a finite-time test of sector independence.

\subsection{Reflected directions and their curvatures}\label{app:reflected-directions}

We can choose coordinates separately in the two sectors because invertible affine changes within each sector preserve the restoring margin in Eq.~\eqref{eq:restoring-margin} (\appref{app:coordinate-mobility}). For semidefinite sectors the criterion in Eq.~\eqref{eq:normalized-stability} applies on the positive subspaces if the mixed block decouples the null spaces (\appref{app:mixed-hessian-general}).

\begin{figure*}
\includegraphics[width=\textwidth]{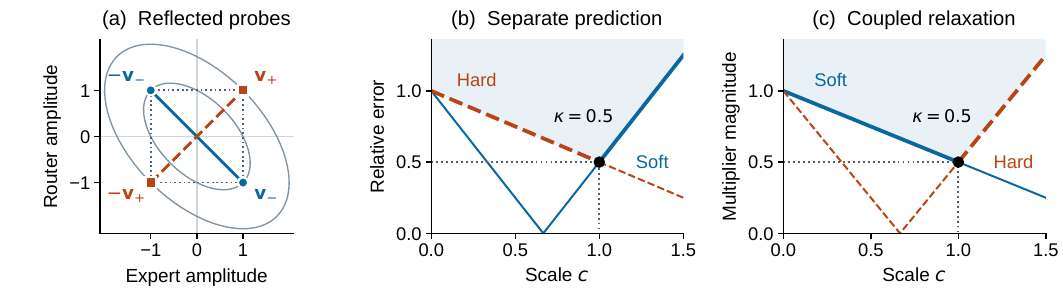}
\caption{The same reflected pair limits prediction and relaxation. (a) At $\kappa=1/2$, the soft probes $\pm\vct v_-$ (circles) and hard probes $\pm\vct v_+$ (squares) project onto the same two points on each axis but lie on different cost contours. Axes show restoring coordinates in units of $1/b$ [Eq.~\eqref{eq:reflected-directions}]. The scale $c$ multiplies (b) the separate gradient predictor $(1-\kappa^2)\mat H_{\mathrm{bd}}\vct v$ and (c) the mobility $\mat H_{\mathrm{bd}}^{-1}$ acting on the joint gradient. Soft (solid) and hard (dashed) branches exchange roles. The worst relative error in the dual restoring norm and the spectral radius (thick envelopes) coincide for all $c$ and reach $\kappa$ at $c=1$ (dots).}
\label{fig:reflected-limits}
\end{figure*}

For a leading singular pair, the reflection $\mat R=\diag(\Id_X,-\Id_U)$ reverses the router displacement and interchanges the soft and hard directions. With $b>0$ chosen for unit Euclidean norm, these directions are
\begin{equation}
\vct v_\pm=\frac{1}{b}\begin{pmatrix}
\mat H_X^{-1/2}\vct\chi_1\\
\pm\mat H_U^{-1/2}\vct\psi_1
\end{pmatrix}.
\label{eq:reflected-directions}
\end{equation}
Their curvatures are
\begin{equation}
\vct v_\pm\trans\mat H\vct v_\pm=\frac{2(1\pm\kappa)}{b^2}.
\label{eq:reflected-directional-curvature}
\end{equation}
The coupling reduces the restoring cost by a fraction $\kappa$ along the soft direction and increases it by the same fraction along the hard direction. Indeed $\mat H\vct v_\pm=(1\pm\kappa)\mat H_{\mathrm{bd}}\vct v_\pm$, so $\vct v_-$ becomes marginal at $\kappa=1$. The singular vectors orient the two axes so that the mixed entry is positive for $\kappa>0$ [Fig.~\ref{fig:reflected-limits}(a)].

\subsection{Equality in the prediction and relaxation bounds}\label{app:optimal-update}

For a positive-definite total Hessian, we compare a prediction with the linear gradient response $\mat H\vct v$ in restoring coordinates. Transforming the gradient by $\mat H_{\mathrm{bd}}^{-1/2}$ preserves its pairing with the transformed displacement. The resulting dual norm is the largest pairing with a displacement of unit norm in $\mat H_{\mathrm{bd}}$. Half its square is the maximum decrease of the quadratic loss model with the mixed block omitted.

For a displacement $\vct v=\col(\vct x,\vct u)$, allow any separate predictor $F(\vct v)=\col(F_X(\vct x),F_U(\vct u))$ with $F(0)=0$, including nonlinear maps. The minimax relative vector error is
\begin{equation}
 E_{\mathrm{v}}=\inf_F\sup_{\vct v\ne0}
 \frac{\|\mat H\vct v-F(\vct v)\|_{\mat H_{\mathrm{bd}}^{-1}}}{\|\mat H\vct v\|_{\mat H_{\mathrm{bd}}^{-1}}}.
\end{equation}
If we score the same sector predictions only by the norm of their combined response, the minimax error is
\begin{equation}
E_{\mathrm{n}}=\inf_F\sup_{\vct v\ne0}
\left|1-\frac{\|F(\vct v)\|_{\mat H_{\mathrm{bd}}^{-1}}}
{\|\mat H\vct v\|_{\mat H_{\mathrm{bd}}^{-1}}}\right|.
\end{equation}

To prove the prediction part of Eq.~\eqref{eq:separate-gradient-minimax}, evaluate a separate predictor on $\pm a\vct v_+,\pm a\vct v_-$ with $a>0$. Since each pair samples both signs in each sector [Fig.~\ref{fig:reflected-limits}(a)] and squared lengths add across sectors, the root mean square (RMS) of the predicted norms is identical for the two pairs. In units of $a\sqrt2/b$, the true norms are $1\pm\kappa$, so a worst-case relative error $e<1$ requires the common RMS $r$ in these units to satisfy
\begin{equation}
 (1-e)(1+\kappa)\le r\le (1+e)(1-\kappa).
 \label{eq:reflected-gradient-bound}
\end{equation}
The interval is nonempty only for $e\ge\kappa$. By the reverse triangle inequality $E_{\mathrm v}\ge E_{\mathrm n}\ge\kappa$. At equality $r=1-\kappa^2$, suggesting
\begin{equation}
 F_*(\vct v)=(1-\kappa^2)\mat H_{\mathrm{bd}}\vct v .
\end{equation}

On a normalized Hessian mode with eigenvalue $1\pm s_j$, the relative error of $F_*$ is $|1-(1-\kappa^2)/(1\pm s_j)|\le\kappa$ since $s_j\le\kappa$. On any unpaired mode the error is $\kappa^2$. Orthogonality in restoring coordinates extends the bound to arbitrary superpositions. Thus a linear predictor attains both bounds even in the larger class of nonlinear predictors.

For relaxation under the joint gradient, take a fixed mobility $\mat\Gamma=\diag(\mat\Gamma_X,\mat\Gamma_U)$ with positive-definite blocks. Reflection preserves kinetic length, so the Rayleigh quotients
\begin{equation}
 \mathcal R_\pm=\frac{\vct v_\pm\trans\mat H\vct v_\pm}
 {\vct v_\pm\trans\mat\Gamma^{-1}\vct v_\pm}
\end{equation}
are proportional to $1\pm\kappa$ by Eq.~\eqref{eq:reflected-directional-curvature}. Since $\mat\Gamma\mat H$ is self-adjoint in the kinetic metric, both lie in $[1-\rho,1+\rho]$ for $\rho=\rho(\mat J)$. Hence
\begin{equation}
\begin{aligned}
 (1-\rho)(1+\kappa)&\le (1+\kappa)\mathcal R_-\\
 &=(1-\kappa)\mathcal R_+\le(1+\rho)(1-\kappa).
\end{aligned}
\end{equation}
This is the same constraint as Eq.~\eqref{eq:reflected-gradient-bound}, with $e=\rho$ and $r=(1+\kappa)\mathcal R_-$. It gives the relaxation bound in Eq.~\eqref{eq:separate-gradient-minimax}.

The ratio $\chi$ of the largest to the smallest eigenvalue of $\mat\Gamma\mat H$ satisfies $\chi\ge\mathcal R_+/\mathcal R_-$. The block inverse minimizes both the eigenvalue ratio and the relaxation factor, since the two quotients are then the extreme stiffnesses $1\pm\kappa$. Thus
\begin{equation}
 \chi_{\min}=\frac{1+\kappa}{1-\kappa},\qquad
 \min_{\mat\Gamma_X,\mat\Gamma_U\succ0}\rho(\mat J)
 =\frac{\chi_{\min}-1}{\chi_{\min}+1}=\kappa .
\end{equation}

At any optimum, $\rho=\kappa$ forces the two quotients to reach opposite spectral endpoints. Equality in the Rayleigh bounds makes both trial directions eigenvectors, so
\begin{equation}
\mat J\vct v_-=\kappa\vct v_-,\quad \mat J\vct v_+=-\kappa\vct v_+.
\label{eq:optimal-leading-reflection}
\end{equation}

For $0<\kappa<1$, resolve the reflected pair into its two sector components, $\vct e_X=(\vct v_++\vct v_-)/2$ and $\vct e_U=(\vct v_+-\vct v_-)/2$. Adding and subtracting the two relations in Eq.~\eqref{eq:optimal-leading-reflection} gives
\begin{equation}
\mat J\vct e_X=-\kappa\vct e_U,\quad \mat J\vct e_U=-\kappa\vct e_X.
\end{equation}
Under every optimal block-diagonal mobility, one step maps $(x,u)$ in this basis to $-\kappa(u,x)$ and two steps return $\kappa^2(x,u)$. This axis exchange is the linear counterpart of Eq.~\eqref{eq:prototype-axis-exchange}, up to a reversal of the router sign. At $\kappa=0$, self-adjointness enforces $\mat J=0$ and fixes the optimal mobility uniquely.

To compare prediction with relaxation, multiply the optimal predictor $F_*$ and the mobility $\mat H_{\mathrm{bd}}^{-1}$ by the same $c>0$ [Fig.~\ref{fig:reflected-limits}(b,c)]. Since $(1-\kappa^2)/(1\pm\kappa)=1\mp\kappa$, the relative error on $\vct v_\pm$ is $|1-c(1\mp\kappa)|$, the multiplier magnitude on $\vct v_\mp$. The soft and hard probes thus exchange roles. Both maxima occur at the spectral endpoints, so the worst relative error equals the spectral radius for every $c>0$.

The common optimum also determines the relaxation time through the angle between the sectors. For $\kappa<1$, the joint Hessian defines an inner product in which the columns of $\mat H_A^{-1/2}$ form an orthonormal basis for sector $A$. The cross Gram matrix of the two bases is $\mat K$, so the $s_j$ are the cosines of the principal angles between the sectors. In particular, $\kappa$ is the largest inner product between unit vectors drawn one from each sector. At threshold the metric itself becomes singular.

For $0<\kappa<1$ the smallest principal angle $\theta_{\min}$ sets the optimal $e$-folding time in steps,
\begin{equation}
 \tau_{\mathrm{opt}}=\frac{1}{-\log\kappa}
 =\frac{1}{-\log(\cos\theta_{\min})}
 \sim\frac{2}{\theta_{\min}^2}
 \quad(\theta_{\min}\to0).
 \label{eq:optimal-angle-time}
\end{equation}
As $\kappa\uparrow1$, the two optimal multipliers approach $+1$ and $-1$ simultaneously.

\subsection{Attaining the four-probe error bound}\label{app:reflection-retention}

Equation~\eqref{eq:separate-gradient-minimax} concerns gradient changes over all directions at a single point. The same reflection gives a sharp error bound for separate endpoint maps at any fixed time, even for nonlinear updates.

Use the reflection $\mat R$ of \appref{app:reflected-directions} to form $\vct p_\pm=\col(\vct x,\pm\vct u)/b$, with $b>0$ chosen for unit norm in a positive-definite block-diagonal input metric $\mat\Omega_0$. The directions need not be leading singular vectors. From the same reference $\vct z_0$ apply all four perturbations $\pm a\vct p_+$ and $\pm a\vct p_-$ at amplitude $a>0$ under common controls.

Let $\Phi^{(n)}$ denote the composition of the first $n$ updates. In a common positive-definite block-diagonal endpoint metric $\mat\Omega_n$, for any unit input direction $\vct v$ we define the perturbation retention $S$ as the ratio of final to initial distance from the unperturbed trajectory,
\begin{equation}
S(\vct v,a,n)=\frac{\|\Phi^{(n)}(\vct z_0+a\vct v)-\Phi^{(n)}(\vct z_0)\|_{\mat{\Omega}_n}}{a}.
\end{equation}
Averaging its square over the two signs of the initial perturbation gives
\begin{equation}
P_\pm(a,n)=\frac{1}{2}\bigl[S(\vct p_\pm,a,n)^2+S(-\vct p_\pm,a,n)^2\bigr].
\end{equation}

If the final coordinates of each sector depend only on its own initial coordinates, the means for the two directions satisfy $P_-=P_+$ even for nonlinear evolution. Indeed, squared lengths add across sectors and each sector samples both signs once in either pair. Unequal mean squared retentions therefore rule out every such separate endpoint map.

For four positive retentions let $e$ be the largest relative error in predicting them by a separate map. The two pairs must again have the same predicted RMS retention. Comparing this prediction with $\sqrt{P_-}$ and $\sqrt{P_+}$ gives
\begin{equation}
 e\geq e_*\equiv\frac{|\sqrt{P_-}-\sqrt{P_+}|}{\sqrt{P_-}+\sqrt{P_+}}.
 \label{eq:separable-retention-error-bound}
\end{equation}
To attain $e_*$, we seek squared distances that add across sectors while giving the same RMS retention for both pairs.

At fixed amplitude $a$ and horizon $n$, write $r_\pm=\sqrt{P_\pm}$. Relabel the pairs so that $r_-\ge r_+$. For $e_*$ in Eq.~\eqref{eq:separable-retention-error-bound}, $(1-e_*)r_-=(1+e_*)r_+$. We rescale the minus and plus retentions by $1-e_*$ and $1+e_*$, respectively. The $2\times2$ table $Q_{ij}$ of their squares, indexed by sector signs, then has equal sums along the two diagonals. A smallest entry $Q_{kl}$ gives the nonnegative additive decomposition
\begin{equation}
 Q_{ij}=Q_{il}+(Q_{kj}-Q_{kl}).
\end{equation}
For nonzero displacements in both sectors, choose expert and router endpoint displacements along fixed unit vectors of their respective metrics with lengths $a\sqrt{Q_{il}}$ and $a\sqrt{Q_{kj}-Q_{kl}}$. Each sector map can be interpolated smoothly through the reference and the two displaced inputs. This realizes all four adjusted norms with worst relative error $e_*$. If one initial displacement vanishes, the probes coincide in pairs and the other sector fits the norms exactly. The lower bound also applies to prescribed separable dynamics or a common fit across horizons, although the interpolating maps constructed here can depend on $a$ and $n$.

The test at a given amplitude and time is one-sided. Under optimal linear relaxation with the same input and endpoint metric, both leading reflected modes retain a fraction $\kappa^n$ [Eq.~\eqref{eq:optimal-leading-reflection}], so equal retentions are compatible with coupled motion.

\subsection{The upper stability boundary}\label{app:upper-boundary}

The upper stability boundary depends on the largest stiffness over all directions. For block-diagonal mobility define the remaining stiffness budget in each sector by
\begin{equation}
\mat D_A=2\mat\Gamma_A^{-1}-\mat H_A,\qquad A=X,U.
\end{equation}
Applying Eq.~\eqref{eq:normalized-stability} to the upper inequality in Eq.~\eqref{eq:joint-step-criterion} gives
\begin{equation}
\mat D_X,\mat D_U\succ0,\quad
\|\mat D_U^{-1/2}\mat H_{UX}\mat D_X^{-1/2}\|_{\mathrm{op}}<1.
\end{equation}
Thus even if each sector alone is below its step limit, the mixed block can exhaust the remaining margin in a joint direction. This is the upper-boundary analogue of the loss of restoration at duplication.

\section{From linear response to critical relaxation}\label{app:relaxation}

As the restoring force vanishes, the time needed to resolve a linear rate diverges. The nonlinear error accumulated over this time limits the initial amplitude. For a balanced split, the same nonlinearity governs relaxation at threshold.

\subsection{Linearization and slopes at the two stability boundaries}\label{app:edge-slope}

For a locally Lipschitz Hessian, set $\Delta\vct z_n=\vct z_n-\vct z_{\mathrm{r}}$ and expand about the fixed reference $\vct z_{\mathrm r}$,
\begin{equation}
\begin{aligned}
\Delta\vct z_{n+1}={}&-\mat\Gamma\nabla_{\vct z}L(\vct z_{\mathrm{r}})\\
&+(\Id-\mat\Gamma\mat H(\vct z_{\mathrm{r}}))\Delta\vct z_n
+\order(\|\Delta\vct z_n\|^2).
\end{aligned}
\end{equation}
The constant drift vanishes at stationarity and cancels in the difference between two nearby trajectories sharing the same reference.

At stationarity we can treat both boundaries together by removing the sign alternation at the upper one. We follow the amplitude $a_n$ of the mode at step $n$ near $m=+1$ and the sign-corrected amplitude $(-1)^na_n$ near $m=-1$. In each case the slow multiplier is an eigenvalue of $\Id-\mat\Gamma\mat H_{\mathrm c}$, with $\mat H_{\mathrm c}=\mat H$ at the restoring threshold and $2\mat\Gamma^{-1}-\mat H$ at the step limit. Write $\xi_{\mathrm c}$ for the corresponding generalized eigenvalue of $\mat H_{\mathrm c}$ relative to $\mat\Gamma^{-1}$. It equals $\xi$ near $m=+1$ and $2-\xi$ near $m=-1$. Along a smooth family of stationary points parameterized by $\varrho$ at fixed $\mat\Gamma\succ0$, suppose $\xi_{\mathrm c}$ is simple and vanishes at $\varrho_*$ with null vector $\vct w_*$. The asterisk denotes evaluation at the crossing, where the logarithmic rate has slope
\begin{equation}
\left.\frac{\dd\gamma}{\dd\varrho}\right|_*
=-\frac{\vct w_*\trans\mat H_{\mathrm c}'(\varrho_*)\vct w_*}
{\|\vct w_*\|_{\mat\Gamma^{-1}}^2}.
\label{eq:edge-control-slope}
\end{equation}
At fixed mobility the generalized eigenvalue problem reduces to a symmetric one. We use the derivative formula for a simple eigenvalue and expand $\log|1-\xi_{\mathrm c}|=-\xi_{\mathrm c}+\order(\xi_{\mathrm c}^2)$. Since $\mat H_{\mathrm c}\vct w_*=0$, terms involving the derivative of any smooth continuation of $\vct w_*$ vanish at the crossing.

The squared kinetic length in Eq.~\eqref{eq:edge-control-slope} becomes the sum of the two response times for the normalized null mode of Sec.~\ref{sec:rates}. As $s=\kappa$ approaches unity from below at fixed mobility, comparison with the relaxation time optimized at each coupling [Eq.~\eqref{eq:optimal-angle-time}] gives
\begin{equation}
\tau_{\mathrm{slow}}=-\frac{1}{\gamma_s}\sim\frac{T_*}{1-\kappa^2},
\qquad
\frac{\tau_{\mathrm{slow}}}{\tau_{\mathrm{opt}}}\longrightarrow\frac{T_*}{2}.
\end{equation}

\subsection{Nonlinear update and finite-time error}\label{app:finite-time-mode-control}

An order-one change in log amplitude takes $n\asymp1/|\gamma|$ steps, where $\asymp$ denotes equality up to positive constant factors. To resolve the rate, we must control the nonlinear corrections that accumulate over this interval. Suppose the update at a fixed point has a uniform remainder $\order(\|\vct z\|_{\mat\Gamma^{-1}}^\nu)$ with $\nu>1$ and the excited mode has maximal $|m|>0$. At a simple restoring crossing $|\gamma|\asymp|\epsilon_s|$. For a mode displacement of initial kinetic length $a>0$, a sufficient condition for linear response over this time is
\begin{equation}
a^{\nu-1}\ll |\epsilon_s|.
\label{eq:critical-amplitude-window}
\end{equation}

For a smooth update ($\nu=2$) it suffices to take $a\ll|\epsilon_s|$. Odd symmetry removes the quadratic term ($\nu=3$), widening the window to $a\ll|\epsilon_s|^{1/2}$. For the balanced split with a positive quartic coefficient, the cubic drift governs relaxation at threshold (Sec.~\ref{sec:critical-relaxation}).

For the balanced contrast of Sec.~\ref{sec:critical-relaxation}, the relation $a=\sqrt{T_*}|A|$ on the critical ray identifies the edge of this wider window with the crossover to nonlinear relaxation for a positive quartic coefficient.

To bound the accumulated error in Eq.~\eqref{eq:critical-amplitude-window}, put the fixed point at the origin and write $\Phi(\vct z)=\mat J\vct z+\vct r_\Phi(\vct z)$ with $\|\vct r_\Phi(\vct z)\|_{\mat\Gamma^{-1}}\le C_\Phi\|\vct z\|_{\mat\Gamma^{-1}}^\nu$ within kinetic distance $r$, $\nu>1$. For $\vct z_0=a\widehat{\vct w}$ along a mode of unit kinetic norm with maximal multiplier modulus $\rho(\mat J)=|m|>0$, iteration gives
\begin{equation}
\vct e_n=\frac{\vct z_n}{am^n}-\widehat{\vct w}
=\frac{1}{am^n}\sum_{k=0}^{n-1}\mat J^{n-1-k}\vct r_\Phi(\vct z_k).
\end{equation}
Since $\mat J$ is self-adjoint in the kinetic metric, the induced operator norm of $\mat J^{n-1-k}$ is $\rho(\mat J)^{n-1-k}$. If $\|\vct z_k\|_{\mat\Gamma^{-1}}\le2a\rho(\mat J)^k\le r$ for all $k<n$, we obtain
\begin{equation}
\|\vct e_n\|_{\mat{\Gamma}^{-1}}\leq
\frac{2^\nu C_\Phi a^{\nu-1}}{\rho(\mat J)}\sum_{k=0}^{n-1}\rho(\mat J)^{(\nu-1)k}\equiv b_n.
\label{eq:finite-time-mode-error}
\end{equation}
At the final step $n_{\mathrm f}$, the conditions $b_{n_{\mathrm f}}\le1/2$ and $2a\max_{0\le k\le n_{\mathrm f}}\rho(\mat J)^k\le r$ close the induction because $b_n$ is nondecreasing.

For uniform $C_\Phi,r$ and bounded $n_{\mathrm f}|\gamma|$, $n_{\mathrm f}\ge1$, we have $b_n=\order(na^{\nu-1})$, yielding Eq.~\eqref{eq:critical-amplitude-window} on the time scale $1/|\gamma|$ at a transverse crossing. At marginality the sum is $n$, so $n_{\mathrm f}a^{\nu-1}\ll1$ and $2a\le r$ suffice.

A small relative error in the state need not imply a small relative error in an observable. If the observable is insensitive to the mode at first order, the nonlinear displacement can contribute to its leading signal. For a smooth observable $O$ with $\mat J_O(0)\vct w=0$ along an eigenmode $\vct w$, the chain rule yields
\begin{equation}
\begin{aligned}
\nabla^2(O\circ\Phi)(0)[\vct w,\vct w]
&=\nabla^2 O(0)[\mat J\vct w,\mat J\vct w]\\
&+\mat J_O(0)\nabla^2\Phi(0)[\vct w,\vct w].
\end{aligned}
\end{equation}
The second term describes the response to the displacement generated by the nonlinear part of the update. It vanishes if $\mat J_O(0)$ vanishes on the entire perturbation space.

For the contrast we can test directly whether the linear term survives. For an initial displacement $a\widehat{\vct w}$ with expert component $a\widehat{\vct w}_X$, the expert-output contrast of Eq.~\eqref{eq:expert-contrast} changes by
\begin{equation}
\delta\vct d(n)=a m^n\mat J_{\vct d,X}\widehat{\vct w}_X+\order(a^2)
\end{equation}
for smooth dynamics and experts. The variance responds at first order if and only if $\langle\vct d,\mat J_{\vct d,X}\widehat{\vct w}_X\rangle\ne0$ at the reference.

\subsection{Contrast symmetry and expansion at duplication}\label{app:contrast-expansion}

The exponent $\nu$ in Eq.~\eqref{eq:finite-time-mode-error} is set by the first nonlinear term in the update. At duplication this term depends on the distribution of the displacement among experts. Consider the down projections and logits of Eq.~\eqref{eq:formation-coordinates} with dense softmax routing. For a centered unit contrast $\vct c$, write
\begin{equation}
 S_j(\vct c)=\sum_i c_i^j,\qquad S_1=0,\quad S_2=1.
 \label{eq:contrast-power-sums}
\end{equation}
At zero, the derivatives of the log-partition function in Eq.~\eqref{eq:bilinear-b} are the cumulants of the uniform distribution over the $c_i$. The fourth cumulant is $S_4/N-3/N^2$, so for $\upsilon=\vct u\trans\vct h$,
\begin{equation}
 N\Psi_{\vct c}(\upsilon)=\upsilon+\frac{1}{2} S_3\upsilon^2
 +\frac{1}{6}\left(S_4-\frac{3}{N}\right)\upsilon^3+\order(\upsilon^4).
\label{eq:contrast-response-expansion}
\end{equation}
In Eq.~\eqref{eq:bilinear}, $S_3$ generates a cubic output term. If each contrast coefficient and its negative occur equally often, $\Psi_{\vct c}$ is odd and the first correction to the quadratic output is of fourth order or higher. For the balanced contrast~\eqref{eq:balanced-contrast}, the partition sum reduces to $N\cosh(\upsilon/\sqrt N)$, giving the exact closed form
\begin{equation}
\Psi_{\vct c^{\mathrm b}}(\upsilon)=\frac{1}{\sqrt{N}}\tanh\left(\frac{\upsilon}{\sqrt{N}}\right).
\label{eq:balanced-tanh}
\end{equation}

With quadratic auxiliary cost, $S_3=0$ removes the cubic output and loss terms along this contrast. For a $C^4$ loss the gradient restricted to this contrast then differs from its linearization by $\order(\|\vct z\|^3)$, giving $\nu=3$ in Eq.~\eqref{eq:finite-time-mode-error} at fixed mobility. Full inversion symmetry further produces an odd update and $\vct z_n(-a)=-\vct z_n(a)$ for opposite initial perturbations.

\subsection{Quartic cost and dynamics within the balanced subspace}\label{sec:quartic-cost}

For the balanced contrast of Eq.~\eqref{eq:balanced-contrast} with fixed common parameters and centered quadratic penalties, the loss is even in $A$. The quadratic term vanishes on the critical ray at threshold. To compute the fourth-order cost, define
\begin{equation}
\widetilde{\bm{\mathcal F}}_j=\frac{1}{j!}\left.\frac{\dd^j}{\dd A^j}\widetilde{\bm{\mathcal F}}(A\vct w_*)\right|_{A=0}.
\end{equation}
The quartic term receives two contributions,
\begin{equation}
\beta_*=\beta_{\mathrm r}+2\widetilde{\bm{\mathcal F}}_2\trans\mat H_\ell\widetilde{\bm{\mathcal F}}_2,
\label{eq:quartic-mechanism}
\end{equation}
where
\begin{equation}
\beta_{\mathrm r}=4\langle\vct\omega,\widetilde{\bm{\mathcal F}}_4\rangle .
\label{eq:quartic-mechanism-b}
\end{equation}
Equation~\eqref{eq:balanced-tanh} supplies the cubic routing response in $\beta_{\mathrm r}$. The second term in Eq.~\eqref{eq:quartic-mechanism} arises from the quadratic loss response to the order-$A^2$ output.

To project the update onto the critical mode, write $\vct z=A\vct w_*+\vct y$ with $\vct w_*\trans\mat\Gamma^{-1}\vct y=0$. We extend the map to include the control parameter, which remains fixed under the update. Under the hypotheses of Sec.~\ref{sec:critical-relaxation}, the symmetry of the center manifold under exchange of the groups implies $\vct y=\order(|\epsilon_s A|+|A|^3)$. At threshold $\vct w_*\trans\mat\Gamma^{-1}\mat J=\vct w_*\trans\mat\Gamma^{-1}$, so the linear image of $\vct y$ has zero projection onto the critical mode. Equation~\eqref{eq:general-logarithmic-rate} gives the linear term in Eq.~\eqref{eq:critical-amplitude}. The quartic cost contributes $-\beta_* A^3/T_*$ to the increment.

Exactly at $\epsilon_s=0$, Eq.~\eqref{eq:critical-amplitude} gives $A(n+1)^{-2}-A(n)^{-2}=2\beta_*/T_*+\order(A(n)^2)$. For $\beta_*>0$ the magnitude decreases to zero from a sufficiently small nonzero initial amplitude. Summing the differences and dividing by $n$ yields $A(n)^{-2}/n\to 2\beta_*/T_*$, proving the algebraic relaxation law.

For $\beta_*>0$ and small $\epsilon_s>0$, dividing the nonzero fixed-point equation by $A$ yields $\epsilon_s-\beta_*A^2$ to leading order. The implicit function theorem in $A^2$ yields the two nearby branches. Differentiating the amplitude update there gives the longitudinal multiplier $1-2\epsilon_s/T_*+\order(\epsilon_s^2)$, with the remaining multipliers in the balanced subspace inside the unit circle.

\subsection{Relaxation of common coordinates}\label{app:common}

The argument above held the mean parameters fixed. We now allow a shared change in the down projections while retaining the symmetric stationary family and the relative Hessian blocks. Within the balanced subspace write $\vct z=A\vct w_*+\vct y$, where $\vct w_*\trans\mat\Gamma^{-1}\vct y=0$ and $\vct y$ includes the common coordinates. Assume that the modes orthogonal to the critical mode in the kinetic metric are strictly stable at threshold, with restricted Hessian $\mat H_S\succ0$. Exchanging the two groups reverses $A$ but leaves the common displacement unchanged, allowing a coupling to $A^2$. Define
\begin{equation}
\vct q\trans\vct y=\left.\frac{\dd^2}{\dd A^2}\bigl[(\nabla L(A\vct w_*))\trans\vct y\bigr]\right|_{A=0}.
\end{equation}
For $\vct y=\order(A^2)$ the terms involving $\vct y$ through fourth order are $\vct y\trans\mat H_S\vct y/2+A^2\vct q\trans\vct y/2$. Substituting $\vct y=-A^2\mat H_S^{-1}\vct q/2$ gives the effective quartic coefficient
\begin{equation}
 \beta_{\mathrm{e}}=\beta_*-\frac{1}{2}\vct q\trans\mat H_S^{-1}\vct q .
 \label{eq:relaxed-quartic}
\end{equation}

When the routing weights sum to one on each token, the common displacement adds $\mat D_{\mathrm c}\vct y$ to the output independently of the logits, with $\mat D_{\mathrm c}$ zero on relative modes. With a nonnegative centered quadratic cost on the common displacement, stationarity requires $\mat D_{\mathrm c}\trans\vct\omega=0$. The mixed cubic derivative is $\vct q=2\mat D_{\mathrm c}\trans\mat H_\ell\widetilde{\bm{\mathcal F}}_2$.

This static elimination also follows from the dynamics. For fixed equivariant block-diagonal mobility and a strictly stable complement, exchange symmetry implies $\Delta A=\order(A^3)$ on the center manifold at threshold. Since $\vct y(A)=\order(A^2)$, invariance requires $\Delta\vct y=\order(A^4)$. Hence the complementary force vanishes through second order, $\mat H_S\vct y=-A^2\vct q/2+\order(A^3)$. The static elimination thus reproduces the correct cubic drift through $A\vct q\trans\vct y$ in the projected gradient.

If $\mat H_\ell$ is positive semidefinite on the span of $\widetilde{\bm{\mathcal F}}_2$ and the image of $\mat D_{\mathrm c}$, the downstream quadratic cost of $A^2\widetilde{\bm{\mathcal F}}_2+\mat D_{\mathrm c}\vct y$ is nonnegative even after minimization. Hence $\beta_{\mathrm r}\le\beta_{\mathrm e}\le\beta_*$. Only the upper bound follows from Eq.~\eqref{eq:relaxed-quartic} alone.

The correction to the quartic cost is independent of the orientation of the contrast. For $\beta_{\mathrm{e}}>0$, Eq.~\eqref{eq:balanced-angular-curvature} still holds at fixed $A$ if the common displacement is held fixed during the rotation. This displacement couples to the angle-independent quadratic output and first affects the angular terms at order $A^5$.

\section{Stability within the two groups of a balanced split}\label{app:within}

A balanced split may relax along the branch and still be unstable within a group. A rotation at fixed expert-output variance probes this instability. For a single critical internal channel and fixed common parameters (Sec.~\ref{sec:secondary}), we derive the transverse spectrum from the angular curvature and the coupling to other internal directions.

\subsection{The cubic interaction and angular curvature}\label{app:angles}

Restricting the loss to the balanced line would eliminate the cubic interaction. Let copy $i$ move by $A_i(\mat X_*,\vct w_U)$ along the critical internal pair of Sec.~\ref{sec:secondary}. For a centered unit contrast $\vct c$, write
\begin{equation}
 \vct A=\col_{i=1}^N A_i=A\vct c,\qquad
 \overline{A^k}=\frac{1}{N}\sum_i A_i^k.
\end{equation}
With $b_t,q_t$ as in Eq.~\eqref{eq:full-centered-cubic-b}, we contract the output change in Eq.~\eqref{eq:bilinear} with the downstream gradient. Equation~\eqref{eq:contrast-response-expansion} gives
\begin{equation}
\begin{aligned}
 \langle\vct\omega_t,\Delta\bm{\mathcal F}(\vct h_t)\rangle
 &=q_t A\Psi_{\vct c}(A b_t)\\
 &=q_t\left(b_t\overline{A^2}+\frac{b_t^2}{2}\overline{A^3}\right)+\order(A^4).
\end{aligned}
\end{equation}
Because the downstream Hessian first enters at $\order(A^4)$ and the quadratic term cancels the sector penalties at threshold, summing over tokens leaves
\begin{equation}
L-L(0)=R_3\sum_i A_i^3+\order(\|\vct A\|^4),
\end{equation}
where $R_3$ is the token sum in Eq.~\eqref{eq:full-centered-cubic-b}.

On the zero-sum subspace the gradient of $R_3\sum_i A_i^3$ has components $3R_3(A_i^2-\overline{A^2})$ and transforms under permutations in the same way as the amplitudes. On the balanced ray $\vct A=A\vct c^{\mathrm b}$ the cubic invariant vanishes, yet its curvature on a centered unit contrast within one half is $\pm6R_3 A/\sqrt N$, with multiplicity $N/2-1$ in each half.

To resolve the stability when the cubic coefficient is small or vanishes, we also need the angular dependence of the fourth-order cost. On the supercritical branch for even $N\ge4$, copy $i$ moves by $c_i^{\mathrm b}\vct w(A)$. Exchange of the halves gives $\vct w(A)=A\vct w_*+\order(A^3)$ in the single-contrast coordinates of Eq.~\eqref{eq:formation-coordinates}.

For centered unit contrasts $\vct t_\pm$ within the two halves, rotate $\vct c^{\mathrm b}$ to $\vct c_\pm(\theta)=\vct c^{\mathrm b}\cos\theta+\vct t_\pm\sin\theta$ at fixed $\vct w(A)$ and control. The auxiliary cost and quadratic output are independent of angle. Using the power sums $S_j$ in Eq.~\eqref{eq:contrast-power-sums}, we collect the terms independent of the contrast, including the downstream quartic cost, in $C(A)$. Equation~\eqref{eq:contrast-response-expansion} gives
\begin{equation}
\begin{aligned}
L_\pm(\theta)={}&C(A)+R_3 A^3 S_3(\vct c_\pm(\theta))\\
 &+R_4 A^4\left[S_4(\vct c_\pm(\theta))-\frac{3}{N}\right]+\order(A^5),
\end{aligned}
\end{equation}
where
\begin{equation}
R_4=\frac{1}{6N}\sum_t q_t b_t^3,\quad \beta_{\mathrm r}=-\frac{8R_4}{N} .
\end{equation}
At balance $S_4-3/N=-2/N$, giving the stated relation to $\beta_{\mathrm r}$ by Eq.~\eqref{eq:quartic-mechanism-b}. Since $\vct c_\pm'(0)=\vct t_\pm$ and $\vct c_\pm''(0)=-\vct c^{\mathrm b}$, both angular derivatives follow from
\begin{equation}
\left.\frac{\dd^2 S_j(\vct c_\pm(\theta))}{\dd\theta^2}\right|_0
=j(j-1)\left(\pm\frac{1}{\sqrt N}\right)^{j-2}-jS_j(\vct c^{\mathrm b}).
\end{equation}
For $j=3,4$ these derivatives are $\pm6/\sqrt N$ and $8/N$, respectively, yielding Eq.~\eqref{eq:balanced-angular-curvature}. Detuning and the cubic correction to $\vct w(A)$ affect the angular terms only from order $A^5$ onward. Smoothness preserves this order under two angular derivatives.

\subsection{From a trial direction to the transverse spectrum}

The rotation probes one direction. To obtain the transverse eigenvalues we must include its coupling to the other internal channels. The centered index space is the orthogonal sum of the balanced line and the two spaces of zero-sum contrasts within the groups. The Hessian and the kinetic metric respect this decomposition. Indeed, invariance under independent permutations in the two groups makes the blocks between groups constant in the expert indices. Within a group, all diagonal blocks are equal and all off-diagonal blocks are equal. On its zero-sum contrasts the operator therefore acts by the same internal matrix, the difference of these two blocks, with multiplicity $N/2-1$ [cf.~Eq.~\eqref{eq:permutation-pairing}].

At threshold each internal problem has one zero stiffness, with all others strictly between zero and two. The balanced mode becomes stable on the emerging branch. For a unit contrast $\vct t_\pm$ in either group, the angular derivative $\vct z'_\pm$ of the parameters has components $t_{\pm,i}\vct w(A)$. Its squared kinetic length is $T_*A^2+\order(A^4)$. At stationarity the angular curvature equals the Hessian quadratic form on this vector. The Rayleigh quotient gives the first diagonal entry $\xi_\pm^{\mathrm{trial}}$ in a kinetic-orthonormal basis starting along $\vct z'_\pm/A$,
\begin{equation}
 \xi_\pm^{\mathrm{trial}}=\frac{L_\pm''(0)}{\|\vct z'_\pm\|_{\mat\Gamma^{-1}}^2}
 =\pm\frac{6R_3 A}{\sqrt N\,T_*}
 -\frac{\beta_{\mathrm r} A^2}{T_*}+\order(|A|^3).
 \label{eq:transverse-quotient}
\end{equation}
Since $\vct w(A)/A=\vct w_*+\order(A^2)$, the first basis vector differs from the critical unit vector by $\order(A^2)$. Choose the rest of the basis smoothly, using the same internal coordinates in both groups at threshold. Interchanging groups sends $A$ to $-A$. With $\mat D_\perp\succ0$ the complementary stiffness at threshold and $\vct p_\perp$ the derivative of the off-diagonal column in the positive group, the two internal stiffness matrices have the form
\begin{equation}
 \begin{pmatrix}
 \xi_\pm^{\mathrm{trial}} & \pm A\vct p_\perp\trans+\order(A^2)\\
 \pm A\vct p_\perp+\order(A^2)&\mat D_\perp+\order(A)
 \end{pmatrix}.
\end{equation}
For the soft eigenvalue $\xi_{\perp,\pm}=\order(|A|)$ the complementary resolvent is $\mat D_\perp^{-1}+\order(|A|)$. Taking the Schur complement after subtracting $\xi_{\perp,\pm}\Id$ yields
\begin{equation}
 \xi_{\perp,\pm}=\xi_\pm^{\mathrm{trial}}-
 A^2\vct p_\perp\trans\mat D_\perp^{-1}\vct p_\perp+\order(|A|^3).
 \label{eq:transverse-stiffness}
\end{equation}
Near onset, one group has negative stiffness for fixed nonzero $R_3$ and both do for $R_3=0$ and $\beta_{\mathrm r}>0$. The other internal stiffnesses remain in $(0,2)$ by continuity, and the longitudinal multiplier lies inside the unit circle by Eq.~\eqref{eq:critical-amplitude}. This proves Eq.~\eqref{eq:balanced-index}.

\subsection{Competing cubic and quartic terms}

If the cubic coefficient decreases with the split amplitude, the linear and quadratic stiffness shifts can become comparable. Only the linear shift changes sign between groups. Set $B_\perp=\beta_{\mathrm{r}}+T_*\vct p_\perp\trans\mat D_\perp^{-1}\vct p_\perp\ge\beta_{\mathrm{r}}$. For a smooth family with a uniform gap from both stability edges in the complementary modes, bounded $T_*$, and uniform remainders, Eqs.~\eqref{eq:transverse-quotient} and~\eqref{eq:transverse-stiffness} yield
\begin{equation}
T_*\max_{\sigma\in\{+,-\}}\xi_{\perp,\sigma}
=\frac{6|R_3 A|}{\sqrt N}-B_\perp A^2+\order(|A|^3).
\end{equation}
Suppose $B_\perp$ has a strictly positive lower bound. Both groups are unstable when $B_\perp|A|$ exceeds $6|R_3|/\sqrt N$ by an amount large compared with $A^2$. The reverse inequality with the same margin leaves one unstable group. Within $\order(A^2)$ of equality, higher-order terms can determine the sign.

For fixed threshold coefficients, the sign of each stiffness also determines which rates enter the comparison with longitudinal relaxation. Let $\gamma_\perp$ denote the rate of the growing transverse mode under consideration. For fixed $R_3\ne0$, we evaluate its stiffness in Eq.~\eqref{eq:transverse-stiffness} at $|A|=\sqrt{\epsilon_s/\beta_*}+\order(\epsilon_s^{3/2})$. For the longitudinal mode with rate $\gamma_\parallel$ we linearize Eq.~\eqref{eq:critical-amplitude} about the nonzero stationary branch. Taking the logarithms of the two multipliers yields
\begin{subequations}\label{eq:balanced-transverse-rates}
\begin{gather}
\gamma_\perp=\frac{6|R_3|}{\sqrt N\,T_*}\sqrt{\frac{\epsilon_s}{\beta_*}}+\order(\epsilon_s),\\
\gamma_\parallel=-\frac{2\epsilon_s}{T_*}+\order(\epsilon_s^2).
\end{gather}
\end{subequations}
For $R_3=0$ and $\beta_{\mathrm r}>0$ both groups instead give
\begin{equation}
 \lim_{\epsilon_s\downarrow0}\frac{\gamma_\perp}{|\gamma_\parallel|}
 =\frac{B_\perp}{2\beta_*}.
\end{equation}
Since $B_\perp\ge\beta_{\mathrm r}$ and the ratio diverges for fixed $R_3\ne0$, each growing transverse mode at fixed threshold coefficients satisfies
\begin{equation}
 \liminf_{\epsilon_s\downarrow0}
 \frac{\gamma_\perp}{|\gamma_\parallel|}
 \ge\frac{\beta_{\mathrm r}}{2\beta_*}.
 \label{eq:transverse-rate-bound}
\end{equation}
For $R_3=0$ and $\beta_{\mathrm r}>0$, equality holds precisely when $\vct p_\perp=0$. When $R_3$ tends to zero with the split amplitude, the linear and quadratic stiffness shifts can cancel in one group. The following example shows how this cancellation reverses the ordering of the rates.

\subsection{Identical balanced trajectories and the transverse crossover}\label{app:crossover}

The regression tasks illustrate why the order of the limits matters. For equiprobable $h=\pm1$, the target shift in Sec.~\ref{sec:balanced-history} takes the values $\pm\delta$ with equal probability in A and is fixed at $\delta$ in B. Let $X_i$ and $u_i$ denote the constant output and router coefficient of expert $i$. For even $N\ge4$, we impose $\sum_i X_i=\sum_i u_i=0$ and use the same positive isotropic penalties $\mu,\lambda$ in both tasks. On the balanced subspace $(X_i,u_i)=c_i^{\mathrm b}(x,u)$, Eq.~\eqref{eq:balanced-tanh} and the target average give, with $L_0=\E_h[(\mathcal F(h)-h)^2]/2$,
\begin{equation}
\mathcal F(h)=\frac{x}{\sqrt N}\tanh\left(\frac{uh}{\sqrt N}\right),\quad L_{\mathrm{A}}=L_{\mathrm{B}}=L_0+\delta^2/2 .
\label{eq:balanced-history}
\end{equation}
The cancellation relies on averaging over all targets. Since the individual residuals can differ between tasks, sampling a mini-batch can break the equality.

Write $(X_*,u_*)$ for the critical expert and router components in this scalar model. Both tasks have mixed entry $-1/N$ on each unit contrast at the origin, so $X_*u_*>0$ on the critical ray. The cubic term in the hyperbolic tangent implies $\beta_{\mathrm{r}}>0$ and squared loss ensures $\beta_*>0$. Equation~\eqref{eq:full-centered-cubic-b} gives $R_{3,{\mathrm{A}}}=0$ and $R_{3,{\mathrm{B}}}=-\delta X_*u_*^2/(2N)$.

To locate the crossover at finite separation, we compute the group Hessians directly. Write $(X_i,u_i)=\sigma(b,a)$ in group $\sigma=\pm1$, where $(b,a)=(x,u)/\sqrt N$. Set $t=\tanh a$, $e_0=1-bt$, and let $\bar\delta$ denote the mean target shift, zero for A and $\delta$ for B.

The weight of each expert in the group is $(1+\sigma ht)/N$ and the mean residual at $h$ is $-e_0 h-\bar\delta$. On a unit contrast within this group, both first output derivatives vanish. The mixed and router second derivatives are $h(1+\sigma ht)/N$ and $\sigma b(1-t^2)/N$, respectively. Averaging their products with the residual and adding the penalties yields the Hessian on this pair of contrasts,
\begin{equation}
 \mat H_\sigma=
 \begin{pmatrix}
 \mu&-\frac{e_0+\sigma\bar\delta t}{N}\\
 -\frac{e_0+\sigma\bar\delta t}{N}&\lambda-\frac{\sigma\bar\delta b(1-t^2)}{N}
 \end{pmatrix}.
\end{equation}
On the nonzero stationary branch $N\mu b=e_0 t$ and $N\lambda a=e_0 b(1-t^2)$. Thus
\begin{equation}
\begin{aligned}
 N^2\det\mat H_\sigma
 &=e_0^2\left[\frac{t(1-t^2)}{a}-1\right]\\
 &-\sigma\bar\delta e_0 t(3-t^2)-\bar\delta^2t^2 .
\end{aligned}
\label{eq:group-determinant}
\end{equation}
Since $\mu>0$, a negative determinant implies precisely one negative direction per contrast. For any fixed $N\mu>0$, stationarity gives $b=t/(N\mu+t^2)=\order(|a|)$. For $\bar\delta=\order(|a|)$ the right side is $-4a^2/3-3\sigma\bar\delta a+\order(a^4)$. In B the group with $\sigma\delta a<0$ therefore loses its negative direction at $|\delta|=4|a|/9+\order(|a|^3)$ as the shift magnitude increases at fixed split. The other group remains unstable in this small-shift regime.

Near this crossing the two leading contributions cancel for one group. To resolve the residual growth in B, take $N\mu=1$, $a>0$, and $\delta=4a/9+r a^3$ with fixed $r$. Substituting $e_0=1/(1+t^2)$ into Eq.~\eqref{eq:group-determinant} yields
\begin{equation}
 N^2\det\mat H_-=\left(3r+\frac{559}{405}\right)a^4+\order(a^6).
\end{equation}
The crossing thus lies at $\delta/a=4/9-(559/1215)a^2+\order(a^4)$. For $r=-1$ the group with negative router displacement has a growing mode with rate of order $a^4$, since the other stiffness has a positive limit. Meanwhile $\epsilon_s=(N^2\mu\lambda)^{-1}-1=10a^2/3+\order(a^4)$. With fixed mobility and the complementary gap, the ratio of this growth rate to the longitudinal relaxation rate tends to zero. Here $R_3$ vanishes with $a$, outside the fixed-coefficient limit of Eq.~\eqref{eq:transverse-rate-bound}.

The fixed-coefficient lower bound in Eq.~\eqref{eq:transverse-rate-bound} is attained in task A, where $R_3=0$ identically. Simultaneous reversal of the centered parameters sends $\mathcal F(h)$ to $-\mathcal F(-h)$ and preserves the loss. Hence $\vct p_\perp=0$ and the correction from the other internal channels vanishes.

\section{Coupling and stability in OLMoE}\label{app:olmoe}

To compare the sensitivity of six-step distances and the upper stability boundary to the expert--router coupling, we evaluate both predictions of Sec.~\ref{sec:rates-training} on the same documents with the same selected expert indices and radial subspace. We then vary the sample or the subspace to assess the sensitivity of the step limits in Fig.~\ref{fig:radial-steps}(b).

\subsection{Perturbation space and loss}

We use the OLMoE-1B-7B checkpoint at 5.033 trillion training tokens, before annealing. The sample comprises 32 documents from each of seven domains of OLMoE-mix-0924~\cite{muennighoff2024olmoe} and may overlap with the pretraining data.

For each token we fix the indices of the eight largest softmax probabilities among the 64 experts at the checkpoint. At every step we recompute the softmax over all experts and retain the eight selected probabilities without renormalization. The weights and the output can therefore change even at fixed indices, allowing both terms in Eq.~\eqref{eq:general-mixed-action} to contribute.

To compare the same pattern of fractional changes in the two sectors, we use paired bases. The expert and router coordinates $\vct x,\vct u\in\R^6$ share a contrast matrix $\mat C\in\R^{64\times6}$ with $\mat C\trans\mat C=64\Id_6$ and $\mat C\trans\vct1_{64}=\vct0_6$. With checkpoint down projections $\mat V_i^0$ and router rows $(\vct\Theta_i^0)\trans$, the radial parameterization is
\begin{equation}
\begin{aligned}
\mat V_i(\vct x)&=[1+(\mat C\vct x)_i]\mat V_i^0,\\
\vct\Theta_i(\vct u)\trans&=[1+(\mat C\vct u)_i](\vct\Theta_i^0)\trans.
\end{aligned}
\label{eq:matched-radial-chart}
\end{equation}
The coordinate norms measure RMS fractional changes. Rescaling an expert rescales its output, whereas rescaling one router row can change all softmax probabilities. We use a linear parameterization because nonlinear terms can change the curvature away from stationarity [Eq.~\eqref{eq:hessian-coordinate-transform}].

For a document sample $\mathcal T$ we use the diagnostic loss
\begin{equation}
L_{\mathcal T}=L_{\mathrm{CE},\mathcal T}+10^{-3}L_{\mathrm{LB},\mathcal T},
\label{eq:diagnostic-loss}
\end{equation}
where $\mathrm{CE}$ denotes mean next-token cross-entropy and $\mathrm{LB}$ denotes a pooled top-$8$ adaptation of the Switch load-balancing loss~\cite{fedus2022switch} acting only on the router. We omit the pretraining $z$-loss~\cite{muennighoff2024olmoe} to isolate load balancing.

For the preselection probabilities $p_i$ and selection indicators $I_i$ of \appref{sec:sparse-channels}, let $\E_{\mathrm P}$ denote the uniform average over token positions and all 16 layers. We form the loss from the selection frequencies $D_i$ and mean softmax probabilities $P_i$,
\begin{equation}
 D_i=\E_{\mathrm P}[I_i],\quad P_i=\E_{\mathrm P}[p_i],\quad L_{\mathrm{LB}}=64\sum_i D_iP_i .
\end{equation}
Each position counts once, so $\sum_iD_i=8$. Differentiating at fixed indices keeps the selection frequencies constant. Only the final router varies, so its probability derivatives enter with weight $1/16$. Expert rescaling acts downstream of that router.

\subsection{Six-step distances}

We apply the four signed probes of \appref{app:reflection-retention} at initial Euclidean distances $a=0.0025$ and $0.005$. We measure distances from the reference trajectory starting at $\vct z_0=\vct 0$. To keep both the largest stiffness and the first displacement small, we set
\begin{equation}
 \eta=\min\left\{\frac{0.10}{\|\mat H_0\|_{\mathrm{op}}},
 \frac{0.005}{\|\nabla L_{\mathcal T}(\vct z_0)\|}\right\}.
\end{equation}
The spectral bound sets the step size. At both amplitudes the measured RMS retentions $\sqrt{P_-}$ and $\sqrt{P_+}$ differ, excluding independent evolution by Eq.~\eqref{eq:separable-retention-error-bound}.

To determine how much of the coupling is needed to account for this difference, we first approximate the normalized mixed block $\mat K$ by a scalar multiple of the identity in the paired bases, keeping the diagonal blocks of $\mat H_0$ fixed. The choice $\alpha=\tr\mat K/6$ minimizes $\|\mat K-\alpha\Id\|_{\mathrm F}$.

\begin{table}
\caption{Perturbation retention after six steps in OLMoE at fixed expert indices. Soft and hard denote the lower- and higher-curvature probes. Measured RMS retentions agree across amplitudes to the precision shown. Errors are relative to the measured distances from the reference trajectory and maximized over four probes.}
\label{tab:retention}
\begin{ruledtabular}
\begin{tabular}{lcccc}
& \multicolumn{2}{c}{Retention (\%)} & \multicolumn{2}{c}{Max.\ error (\%)}\\
Source & Soft & Hard & $a=0.0025$ & $a=0.005$\\
\hline
Measured & 94.59 & 67.11 & --- & ---\\
Scalar & 93.13 & 68.41 & 2.02 & 2.12\\
Full & 94.57 & 67.44 & 0.58 & 0.67\\
Along path & 94.59 & 67.11 & 0.094 & 0.19\\
\end{tabular}
\end{ruledtabular}
\end{table}

Comparing the scalar and full models in Table~\ref{tab:retention} isolates the effect of the directional structure of $\mat K$. We iterate each frozen linear map six times. To isolate the effect of the changing Hessian, we then evaluate $\mat H_n$ on the reference path and use $(\Id-\eta\mat H_5)\cdots(\Id-\eta\mat H_0)$ in the last row. Halving the perturbation amplitude roughly halves the maximum relative error of the prediction along the path, as expected for a linearization with a quadratic remainder. The errors of the frozen models decrease much less.

\subsection{Alignment and stability along a trajectory}\label{app:directional}

To test whether the radial coupling depends on alignment at fixed perturbation size, we fix the router directions and replace each down-projection perturbation by $(\mat C\vct x)_i\mat Q\mat V_i^0$ with a common skew-symmetric orthogonal $\mat Q$. The largest Euclidean principal cosine between the subspaces of first-order block output changes induced by the two sectors falls from $0.84$ to a median of $0.0026$ over five rotations. These rotations preserve the Gram matrix of the parameter perturbations and make the induced change in each expert output orthogonal to that output. They reduce $\kappa$ from $0.759$ to $0.048$--$0.124$. In the radial subspace the contribution from the linearized block output has the larger operator norm, whereas network curvature dominates in all five rotations [Fig.~\ref{fig:radial-steps}(a)]. At uniform duplication the linearized output change vanishes for centered contrasts, so only network curvature contributes to their mixed task response.

To isolate the effect of motion along the reference trajectory, we return to the radial subspace and use the same trial direction $\vct w$ as at $(\eta_X,\eta_U)=(2.5,2.10)$ in Sec.~\ref{sec:rates-training}. Starting again from the checkpoint, we use $(2.5,2.00)$ for the new reference trajectory, both perturbed runs, and the kinetic metric. For $\vct z_0^\pm=\pm a\vct w$ and $\Delta_\pm\vct z_n=\vct z_n^+-\vct z_n^-$ we measure
\begin{equation}
 \frac{\vct w\trans\mat\Gamma^{-1}\Delta_{\pm}\vct z_n}
 {2a\,\vct w\trans\mat\Gamma^{-1}\vct w}.
\end{equation}
We report the median over $a=10^{-4},5\times10^{-4},10^{-3}$. The largest kinetic stiffness rises from $1.966$ to $2.224$ in one reference step, crossing the upper stability boundary. The normalized projection is $-0.962$ after one step and $1.15$ after two, with all three two-step measurements rounding to $1.15$.

Linearization along the reference trajectory predicts a two-step separation of $2a\mat J_1\mat J_0\vct w$. The product $\mat J_1\mat J_0$ reproduces the measured projection. Since both Jacobians are self-adjoint in the same kinetic metric, this scalar projection alone cannot distinguish the two product orders.

\subsection{Sensitivity of the step limits}\label{app:step-sensitivity}

In paired orthonormal bases of any common dimension, the optimal scalar is the mean diagonal entry of the normalized mixed block. Here $|\tr\mat K|\le\sum_{j=1}^6 s_j\le6\kappa$, so the fitted coupling satisfies $|\alpha|\le\kappa$. The resulting restoring margin $1-|\alpha|$ is therefore at least as large as the full margin $1-\kappa$ [Eq.~\eqref{eq:restoring-margin}]. In the original radial subspace the scalar fit retains $99.4\%$ of $\|\mat K\|_{\mathrm F}^2$ but overestimates the restoring margin by $27.5\%$.

The upper step limit also depends on the remaining stiffness in each sector (\appref{app:upper-boundary}), so the trace bound alone does not order the two limits. To test the sensitivity of the bias in Fig.~\ref{fig:radial-steps}(b), we fix $\eta_X=2.5$ and require the expert update to be stable in isolation. This condition allows a positive interval of router learning rates for the positive-definite Hessians considered here.

Of four contrast matrices generated with the same normalization as $\mat C$, three satisfy the stability condition on the original documents. We compare these three alternatives with $\mat C$ and then vary the data at fixed $\mat C$ using four overlapping samples, each containing 32 of the 64 documents in each domain. For each checkpoint Hessian~\cite{project1release} we recompute $\alpha=\tr\mat K/6$. The scalar fit raises the upper limit in all eight cases, with the test value $\eta_U=2.10$ falling between the two limits only for the original subspace and one alternative on the same documents.

\section{Differentiation in a replicated SmolLM2 layer}\label{app:smollm}

In the replicated SmolLM2-135M layer, the leading singular pair on one batch selects the plane of the critical mode. We compare the response to a fixed router perturbation with the largest coupling on each batch to separate changes in direction from changes in strength. Returning to the source batch, we test whether the training signal at duplication also predicts the stability of the stationary splits.

\subsection{Source mode and finite-amplitude rates}\label{app:source-rate}

We replicate the FFN in layer 20 (zero-based), with hidden dimension $d_h=576$ and intermediate width $d_{\mathrm{ff}}=1536$. At a single checkpoint we use one source batch and eight target batches drawn without overlap from a single shard of the SlimPajama-6B subset~\cite{dkyoon2023subset}. Each batch contains 32 sequences, each contributing 256 input positions to Eq.~\eqref{eq:mixed-hessian-explicit} and 255 shifted targets to the loss.

Write $\mat B_{\mathcal T}=\mat H_{UX,\mathcal T}^{\mathrm{task}}(0)$ for the mixed task block on batch $\mathcal T$. For each batch we form $\mat B_{\mathcal T}\mat B_{\mathcal T}\trans$ in double precision from single-precision features and gradients. Its trace gives $\|\mat B_{\mathcal T}\|_{\mathrm F}^2$. Applying $\mat B_{\mathcal T}\trans$ to the leading router direction and normalizing the result gives the corresponding expert direction.

The source mixed task block has leading singular value $h_1\simeq0.0170$. We set $\mu=h_1$, $\lambda=h_1(1-\epsilon)$ in Eq.~\eqref{eq:specific-hessian} and use $\mat\Gamma_A=\eta_A\Id_A$ for $A=X,U$, with $\eta_X\mu=0.2$.

To measure the growth or decay of the slow mode, we initialize the two trajectories at $\pm a_0$ along the Euclidean unit right eigenvector of $\mat J$ with the largest multiplier. For each sign we project onto the leading singular plane and fit the logarithm of the projected norm against step number. We average the slopes over opposite starts, using the same initial window for both signs and truncating it before either full displacement exceeds $1.4a_0$. The fits span 7--72 updates, or $0.23$--$0.31$ times $1/|\gamma_s|$.

To assess the bias from a finite penalty interval, Fig.~\ref{fig:modal-rates}(b) compares secants computed from the fits in panel (a) with those obtained from the logarithms of the corresponding linear multipliers. Opposite penalty offsets give spectral offsets of unequal magnitude, whose sum is quadratic in the penalty offset to leading order. Consequently, the quadratic and cubic terms in the expansion of the rate both contribute second-order corrections to the secant slope.

The output measurement in Sec.~\ref{sec:generic-local} varies the initial displacement at fixed penalty. At $r_\eta=1$ we fit $\log(\|\Delta\widetilde{\bm{\mathcal F}}\|/\sqrt M)$ over 32 steps at $\epsilon=-0.08$ and 28 at $+0.08$, using the same window for $a_0$ and $a_0/2$. At both offsets the relative discrepancy of the sign-averaged slope from $2\gamma_s$ is below $0.5\%$ at $a_0$.

\subsection{Transfer of the source perturbation}\label{app:transfer}

To determine whether contraction reflects a weaker coupling or a rotation of the unstable mode, we resolve the response to the source perturbation into components parallel and perpendicular to the original direction.

We set $r_\eta=1$ and compare the same batches at $\epsilon=\pm0.08$. The offsets change only the penalty, leaving the mixed task block of each batch unchanged. The softest source Hessian mode is $\vct w=\col(p\vct v_X,-q\vct v_U)$, where $\vct v_X,\vct v_U$ are the leading right and left singular vectors of the source mixed block $\mat H^{\mathrm{task}}_{UX}$. The unit vector $(p,-q)\trans$, $p,q>0$, corresponds to the smaller eigenvalue of $\left(\begin{smallmatrix}\mu&h_1\\h_1&\lambda\end{smallmatrix}\right)$.

\begin{figure*}
\includegraphics[width=\textwidth]{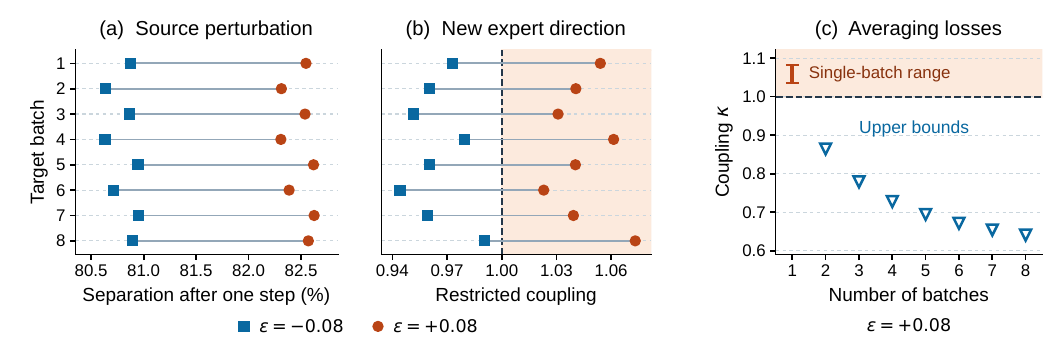}
\caption{Redirection of the instability and stabilization by averaging in the replicated SmolLM2 layer. (a) Separation after one step from opposite starts along the source mode, relative to the initial separation. (b) Largest normalized coupling for the source router direction and an expert direction orthogonal to the source expert direction. (c) At $\epsilon=+0.08$ the bar spans the eight individual values of the unrestricted coupling $\kappa$. For each subset size, triangles show the largest bound on $\kappa$ for equally weighted losses, obtained by taking the square root in Eq.~\eqref{eq:pooled-gram}. Shading in (b) and (c) marks couplings above the threshold for negative curvature.}
\label{fig:sample-transfer}
\end{figure*}

At each offset we keep the source penalties fixed across batches. For initial states $\vct z_0^\pm=\pm a_0\vct w$ with iterates $\vct z_n^\pm$, let $\vct D=[(\vct z_1^+-\vct z_0^+)-(\vct z_1^--\vct z_0^-)]/(2a_0)$ denote the normalized difference of the increments. Figure~\ref{fig:sample-transfer}(a) shows the square root of the relative squared separation
\begin{equation}
 \frac{\|\vct z_1^+-\vct z_1^-\|^2}{4a_0^2}
 =1+2\vct w\trans\vct D+\|\vct D\|^2.
\end{equation}
At the positive offset the trajectories separate on the source batch, whereas on each target their separation falls to $82.3$--$82.6\%$ of its initial value in one step. The squared norm includes motion perpendicular to $\vct w$, which can offset a negative projection. To isolate the change along the source mode we project the difference of the increments onto $\vct w$ and divide by $2a_0$. For a target batch $\mathcal T$, the update Jacobian $\mat J_{\mathcal T}$ predicts
\begin{equation}
g_{\mathcal T}=\vct w\trans(\mat J_{\mathcal T}-\Id)\vct w.
\end{equation}

Only the mixed term in this projection depends on the batch. We measure the expert response to a unit displacement along the source router direction in units of the leading source singular value $h_1$,
\begin{equation}
\vct y_{\mathcal T}=\frac{1}{h_1}\mat B_{\mathcal T}\trans\vct v_U.
\label{eq:target-response}
\end{equation}
Its signed projection on the source expert direction and the length of its perpendicular component are
\begin{equation}
d_{\mathcal T}=\vct v_X\trans\vct y_{\mathcal T},\quad b_{\mathcal T}=\|\vct y_{\mathcal T}-d_{\mathcal T}\vct v_X\|.
\end{equation}

Only the parallel component contributes to the feedback along the source mode. Substituting the mixed response into the projection along $\vct w$ gives the condition for positive projected growth in the linearization,
\begin{equation}
 d_{\mathcal T}>
 \frac{\mu p^2+\lambda q^2}{2h_1pq}
 \ge\frac{\sqrt{\mu\lambda}}{h_1}.
 \label{eq:prescribed-growth-test}
\end{equation}

At $\epsilon=+0.08$, $d_{\mathcal T}$ must exceed about $0.959$ [Eq.~\eqref{eq:prescribed-growth-test}]. On the source batch $d_{\mathcal T}=1$ and $g_{\mathcal T}\simeq+0.0082$. On the targets the response retains nearly its full length, $\|\vct y_{\mathcal T}\|=0.98$--$1.03$, but its projection falls to $d_{\mathcal T}=0.0076$--$0.026$, far below threshold.

To test whether the perpendicular component can still drive growth, we fix the router direction $\vct v_U$ and vary the expert direction in the orthogonal complement of $\vct v_X$. Projecting onto this complement gives a maximum normalized coupling of $h_1b_{\mathcal T}/\sqrt{\mu\lambda}=1.023$--$1.073$ [Fig.~\ref{fig:sample-transfer}(b)]. Thus on every target the original router direction can produce negative joint curvature with a suitable expert displacement.

Conversely, for fixed $\vct v_X$, maximizing over unit router directions gives $\|\mat B_{\mathcal T}\vct v_X\|/\sqrt{\mu\lambda}$. This quantity vanishes if the expert perturbation preserves each expert output to first order on every target input [Eq.~\eqref{eq:general-mixed-action}]. For the source expert direction $\vct v_X$ the maximum is only $0.022$--$0.034$. At $\epsilon=-0.08$ even the maximum over both directions ranges from $0.955$ to $0.999$, below threshold on all eight targets.

Part of this asymmetry is expected from the dimensions of the two sectors. For a uniform unit vector $\vct r$ in $D$ dimensions, $\E[\vct r\vct r\trans]=\Id/D$, so the RMS response is $\|\mat B_{\mathcal T}\|_{\mathrm F}/\sqrt D$, with $D=d_h$ for router perturbations and $D=d_h d_{\mathrm{ff}}$ for expert perturbations. The corresponding ratio $\sqrt{d_{\mathrm{ff}}}\simeq39$ lies within the measured range of $31$--$47$ for $\|\mat B_{\mathcal T}\trans\vct v_U\|/\|\mat B_{\mathcal T}\vct v_X\|$. The magnitude ratio alone thus gives little information about alignment across batches.

The strong response to the source router direction on each target leaves open whether a single expert direction also supports growth on several targets. At $\epsilon=+0.08$ we can test this by allowing the router direction and the relative amplitude to vary independently on each batch.

For target batch $\mathcal T_i$ define $\mat K_i=\mat B_{\mathcal T_i}/\sqrt{\mu\lambda}$. Suppressing the batch index, let $s_1,s_2$ denote the two largest singular values of $\mat K$ and $\vct\chi_1$ its leading expert direction. On all eight targets $s_1>1>s_2$. For a fixed unit expert direction $\vct e$, maximizing the normalized coupling over router directions gives $\|\mat K\vct e\|$. Negative curvature therefore requires
\begin{equation}
 1<\|\mat K\vct e\|^2
 \le s_2^2+(s_1^2-s_2^2)|\vct\chi_1\trans\vct e|^2 .
 \label{eq:single-target-overlap}
\end{equation}

Equation~\eqref{eq:single-target-overlap} requires a squared overlap above $(1-s_2^2)/(s_1^2-s_2^2)$, which ranges from $0.799$ to $0.912$ across targets. Yet the maximum absolute inner product between distinct leading expert directions is only $0.0463$. The leading router directions, in contrast, have absolute overlaps of $0.986$--$0.994$ with the source direction $\vct v_U$.

\subsection{A spectral bound across batches}\label{app:average}

The same spectral bound can test whether averaging restores positive curvature and whether a single expert direction supports negative curvature on several batches. We use the common diagonal Hessian blocks at duplication to average the normalized mixed blocks directly.

Let $S$ be a nonempty set of target batches at $\epsilon=+0.08$ and $\overline{\mat K}_S=\frac{1}{|S|}\sum_{i\in S}\mat K_i$ their mean normalized mixed block. For the source router direction $\vct v_U$, the mean response has length $\|\overline{\mat K}_S\trans\vct v_U\|$, obtained by averaging the vectors in Eq.~\eqref{eq:target-response} and dividing the norm of their mean by $\sqrt{1-\epsilon}$. Across the eight targets the individual responses have RMS length $1.046$. Their mean has length $0.404$, compared with $1.046/\sqrt{8}\simeq0.370$ for mutually orthogonal responses of the same lengths.

This directional measurement gives a lower bound on the operator norm. To test for positive curvature we seek an upper bound valid for every direction. For batch $i$, write $s_{1,i},s_{2,i}$ for the two largest singular values and $\vct\chi_{1,i}$ for the leading expert direction. Form $\mat W$ with columns $\sqrt{s_{1,i}^2-s_{2,i}^2}\,\vct\chi_{1,i}$ for $i\in S$.

For a unit expert direction $\vct e$, the weighted squared overlaps in the upper bound of Eq.~\eqref{eq:single-target-overlap} sum to $\|\mat W\trans\vct e\|^2$. Convexity of the squared norm and maximization over $\vct e$ give
\begin{equation}
\begin{aligned}
 \|\overline{\mat K}_S\|_{\mathrm{op}}^2
 &\le \max_{\|\vct e\|=1}\frac{1}{|S|}\sum_{i\in S}\|\mat K_i\vct e\|^2\\
 &\le \frac{\sum_{i\in S}s_{2,i}^2+\lambda_{\max}(\mat W\trans\mat W)}{|S|}.
\end{aligned}
\label{eq:pooled-gram}
\end{equation}
For every subset with $|S|\ge2$, the square root of the upper bound is below $0.865$. For all eight targets the bound tightens to $\kappa<0.641$ [Fig.~\ref{fig:sample-transfer}(c)].

In particular, for any unit $\vct e$ and any pair of targets, the RMS of $\|\mat K_i\vct e\|$ lies below $0.865$. At least one norm is below unity. Thus no two targets admit a common expert direction of negative joint curvature, even if we choose the router direction and the relative amplitude separately on each batch.

The bound on $\|\overline{\mat K}_S\|_{\mathrm{op}}$ implies that the Hessian of the mean loss is positive definite [Eq.~\eqref{eq:normalized-stability}]. Since $\lambda<\mu$ and $\eta_X=\eta_U=0.2/\mu$, the largest kinetic stiffness is at most $0.2(1+\|\overline{\mat K}_S\|_{\mathrm{op}})<0.373$, which also ensures discrete stability [Eq.~\eqref{eq:joint-step-criterion}].

The same separation persists as the penalty varies. If we vary only the router penalty $\lambda=h_1(1-\epsilon)$, each $\mat K_i$ scales by $\sqrt{0.92/(1-\epsilon)}$ relative to its value at $\epsilon=0.08$. Throughout $0.05\le\epsilon\le0.28$, the fixed router direction $\vct v_U$ therefore gives a restricted coupling above $1.02\sqrt{0.92/0.95}>1$ on every target [Fig.~\ref{fig:sample-transfer}(b)]. For $|S|\ge2$, the upper bound in Eq.~\eqref{eq:pooled-gram} remains below $0.865^2(0.92/0.72)<1$. No common expert direction can therefore support negative curvature on two targets. Every such average remains locally stable with maximum kinetic stiffness below $0.4$.

\subsection{Stationary splits on the source batch}\label{app:split-data}

On the source batch the nonzero balanced solutions at $\epsilon=0.02,0.04,0.08$ satisfy $\|\nabla L\|/(h_1\|\vct z\|)<10^{-9}$ at fixed common coordinates. The two largest singular values at duplication are $0.0170$ and $0.00831$, so the leading channel is isolated. We use the signs in Eq.~\eqref{eq:balanced-contrast} and orient $\vct w_*$ so that $A>0$.

With $\eta_X=\eta_U=0.2/h_1$ and $\|\vct w_*\|^2=2/h_1$, Eq.~\eqref{eq:projected-critical-amplitude} gives $A=(h_1/2)\vct w_*\trans\vct z$. At threshold $\eta_X\mu=\eta_U\lambda_{\mathrm c}=0.2$, so $\tau_X^*=\tau_U^*=5$ and $T_*=10$.

To estimate the signed cubic coefficient from the two transverse spectra, let $\xi_{\perp,+}$ and $\xi_{\perp,-}$ denote the smallest kinetic stiffnesses within the positive and negative halves, respectively. At order $A^2$, routing and coupling to the noncritical modes shift the two stiffnesses equally, so their contributions cancel in the difference. Equations~\eqref{eq:transverse-quotient}--\eqref{eq:transverse-stiffness} therefore give
\begin{equation}
 \frac{\sqrt N\,T_*}{12A}
 \bigl(\xi_{\perp,+}-\xi_{\perp,-}\bigr)
 = R_3+\order(A^2).
\label{eq:cubic-from-spectrum}
\end{equation}

For centered displacements within either pair the first variation of the mixture output vanishes and the down projections enter linearly, so $\mat H_X=h_1\Id$. We diagonalize on the direct sum of the router space and the range of $\mat H_{XU}$, since all remaining eigenvalues equal $h_1$. Multiplication by $0.2/h_1$ converts curvature to kinetic stiffness. At each offset the two transverse blocks together have one negative eigenvalue and maximum stiffness below $0.42$.

We can also estimate $R_3$ without diagonalizing the group Hessians. Rotating toward a contrast within each pair in turn probes the transverse curvature at fixed expert-output variance. We keep the internal displacement and pair labels fixed. Equation~\eqref{eq:balanced-angular-curvature} gives
\begin{equation}
\frac{\sqrt N}{12A^3}[L_+''(0)-L_-''(0)]=R_3+\order(A^2).
\label{eq:cubic-from-rotation}
\end{equation}
A cubic term alone gives equal and opposite angular curvatures. At all three stationary splits in SmolLM2 we find $L_+''(0)>0$ and $L_-''(0)<0$. At $\epsilon=0.08$ the magnitudes of the two curvatures lie $13.7\%$ below and $8.0\%$ above the cubic prediction, respectively. Including the quartic term from duplication reduces both discrepancies to below $2.9\%$ of the corresponding corrected predictions.

While the difference of the angular curvatures isolates the cubic term, their sum cancels it. This gives the leading estimate $-[L_+''(0)+L_-''(0)]/(2A^4)$ of $\beta_{\mathrm r}$ for any even $N\ge4$ [Eq.~\eqref{eq:balanced-angular-curvature}]. At the narrowest split in the replicated SmolLM2 layer ($N=4$), this estimate agrees with the value at duplication to within $1\%$. The spectral and angular estimates of $R_3$ in Fig.~\ref{fig:split-rates}(b) use the same stationary amplitudes.

For each rotation we fix $\vct w(A)$ (\appref{app:angles}) and rotate toward $(1,-1,0,0)\trans/\sqrt2$ or $(0,0,1,-1)\trans/\sqrt2$ at constant quadratic cost. We compute the downstream cross-entropy differences in double precision for each sequence before averaging. Richardson extrapolation combines centered second differences at $0.02$ and $0.01$ rad with weights $-1/3$ and $4/3$. Halving or doubling both steps changes $R_3$ by less than $2\times10^{-7}$ in relative terms.

For the rate ratio in Fig.~\ref{fig:split-rates}(c), we compare transverse growth with the longitudinal relaxation predicted by Eq.~\eqref{eq:critical-amplitude}. To identify the longitudinal mode that evolves from the critical direction, we initialize a Lanczos iteration along this direction in the balanced subspace. At all three offsets the resulting Ritz vector has absolute overlap above $0.999$ with the critical direction, and its residual places a positive eigenvalue within $2\times10^{-7}h_1$ of the Ritz value.

At $\epsilon=0.08$, transverse growth is $3.9\%$ faster and longitudinal relaxation $10.9\%$ slower than predicted to leading order. The two corrections raise the rate ratio by $16.6\%$.

\bibliography{refs}
\end{document}